\pdfoutput=1
\documentclass[acmsmall,screen,nonacm]{acmart}

\makeatletter
\@ifpackageloaded{newtxmath}{}{\RequirePackage{amssymb}}
\makeatother
\usepackage{array}
\usepackage{listings}
\usepackage{tikz}
\usetikzlibrary{positioning,calc,arrows.meta,fit}
\usepackage{pgfplots}
\pgfplotsset{compat=1.16}
\usepackage{algorithm}
\usepackage[noend]{algpseudocode}

\lstdefinelanguage{Kotlin}{
  keywords={fun,suspend,val,var,return,class,object,private,if,else,
            when,null,true,false,is,as,in,override},
  sensitive=true,
  comment=[l]{//},
  morecomment=[s]{/*}{*/},
  string=[b]"
}
\definecolor{kwcolor}{RGB}{0,0,180}
\definecolor{typecolor}{RGB}{0,128,128}
\definecolor{strcolor}{RGB}{163,21,21}
\definecolor{cmtcolor}{RGB}{0,128,0}
\definecolor{bgcolor}{RGB}{248,248,248}
\definecolor{barA}{RGB}{78,121,167}
\definecolor{barB}{RGB}{242,142,43}
\definecolor{barC}{RGB}{89,161,79}
\algrenewcommand\algorithmicrequire{\textbf{Input:}}
\algrenewcommand\algorithmicensure{\textbf{Output:}}
\newcommand{\code}[1]{\texttt{#1}}
\newcommand{\vB}{\textsf{1obj}}
\newcommand{\vBB}{\textsf{2obj}}
\newcommand{\vBC}{\textsf{2call}}
\newcommand{\vBT}{\textsf{1obj+TS}}
\newcommand{\vBTT}{\textsf{2obj+TS}}
\newcommand{\vF}{\textsf{1obj+TSBC}}
\newcommand{\vFt}{\textsf{1obj+SBC}}
\newcommand{\vFs}{\textsf{1obj+TBC}}
\newcommand{\vFc}{\textsf{1obj+TSB}}
\newcommand{\vFd}{\textsf{1obj+TSBC}$_{2}$}
\newcommand{\vFh}{\textsf{1obj+TSBC}$_{m}$}
\newcommand{\vFm}{\textsf{1obj+TSB}$^{\ast}$\textsf{C}}
\newcommand{\app}[1]{\textit{#1}}
\newcommand{\circnum}[1]{\tikz[baseline=(n.base)]\node[circle,fill=black,text=white,
  inner sep=0.6pt,minimum size=1.15em,font=\footnotesize\bfseries](n){#1};}

\begin{document}

\title{Points-to Analysis of Kotlin Coroutines for Taint Analysis of R8-Optimized Android Apps}

\author{Minju Kang}
\orcid{0009-0005-4030-6965}
\email{bianka1591@gachon.ac.kr}
\affiliation{%
  \institution{Gachon University}
  \department{Department of Information Security}
  \city{Seongnam}
  \country{Republic of Korea}}

\author{JungWoo Park}
\orcid{0009-0006-3137-4955}
\email{wjddn0623@gachon.ac.kr}
\affiliation{%
  \institution{Gachon University}
  \department{Department of Information Security}
  \city{Seongnam}
  \country{Republic of Korea}}

\author{Kyusang Han}
\orcid{0009-0007-3760-9441}
\email{hksjoe0081@gachon.ac.kr}
\affiliation{%
  \institution{Gachon University}
  \department{Department of Information Security}
  \city{Seongnam}
  \country{Republic of Korea}}

\author{Taejin Lee}
\orcid{0000-0003-3078-3459}
\authornote{Corresponding authors.}
\email{kinjecs0@gmail.com}
\affiliation{%
  \institution{Gachon University}
  \department{Department of Smart Security}
  \city{Seongnam}
  \country{Republic of Korea}}

\author{Seungho Jeon}
\orcid{0000-0002-7116-6062}
\authornotemark[2]
\email{shjeon90@gachon.ac.kr}
\affiliation{%
  \institution{Gachon University}
  \department{Department of Smart Security}
  \city{Seongnam}
  \country{Republic of Korea}}

\begin{abstract}
\begin{sloppypar}
Static taint analysis of Android apps must now analyze release Android application packages (APKs) that are written with Kotlin coroutines and transformed by R8, but existing analyses lose both precision and scalability on such APKs.
Shared objects inside the coroutine runtime, which is the library that schedules and resumes coroutines, merge the objects of all coroutines, and lengthening the context does not remove this merging.
Compiler-generated methods consume the context, so conventional contexts do not distinguish different coroutines.
R8 merges dozens of unrelated lambdas into a single class, and a pointer analysis that analyzes the bodies of all merged lambdas for every lambda object does not complete on some real-world apps.
This paper proposes a context-sensitive pointer analysis that solves these problems with four components.
A pre-analysis code transformation splits the lambda classes merged by R8 and the spill fields of state machines.
A coroutine runtime identification finds the classes and methods of the coroutine runtime in renamed code.
A boundary model does not analyze the bodies of the coroutine runtime, and instead applies rules at each call to the coroutine runtime that keep the objects of different coroutines apart.
A coroutine-sensitive context prepends the call site that started each coroutine to the conventional context.
On CoroBench, a benchmark built in this work, the proposed analysis reduces the false positives of a conventional 1-object-sensitive analysis from 131 to 50 and the false negatives from 26 to 5.
The conventional analysis runs out of memory on 6 of 20 real-world apps, whereas the proposed analysis completes on all 20 apps.
\end{sloppypar}
\end{abstract}

\ccsdesc[500]{Theory of computation~Program analysis}
\ccsdesc[500]{Software and its engineering~Automated static analysis}
\ccsdesc[300]{Security and privacy~Software security engineering}

\keywords{Pointer Analysis, Taint Analysis, Context Sensitivity, Kotlin Coroutines, Android, R8}

\maketitle

\section{Introduction}
\label{sec:introduction}

\begin{sloppypar}
Android apps handle sensitive information such as locations, contacts, and account information, so checking whether an app leaks this information is important for the security and privacy of apps.
Static taint analysis performs this check without executing the app by finding flows from source methods, which produce sensitive information, to sink methods, which send information out of the app~\cite{arzt2014flowdroid,li2015iccta,wei2014amandroid,gordon2015droidsafe,huang2015droidinfer}.
The precision and scalability of a static taint analysis are determined by its underlying pointer analysis~\cite{grech2017ptaint}, because the points-to sets that the pointer analysis computes determine the variables and fields through which a tainted object reaches a sink.
\end{sloppypar}

\begin{sloppypar}
Android apps were long written in Java, but since 2019 Android has recommended Kotlin for writing apps~\cite{android2019kotlinfirst}.
Android recommends Kotlin coroutines for running long-running tasks off the main thread~\cite{android2024coroutines}, and released apps are built in release mode, in which R8 renames identifiers, merges classes, and inlines methods~\cite{android2025r8}.
The input of a static taint analysis is therefore a release APK that is written with coroutines and transformed by R8.
\end{sloppypar}

\begin{sloppypar}
Existing static taint analyses are imprecise and costly on such APKs.
Consider two coroutines that call the same suspend function, the first coroutine with a tainted object and the second coroutine with a clean object.
At run time, no tainted object reaches the sink of the second coroutine.
However, the result of the suspend function passes through a queue object of the library \code{kotlinx.coroutines}~\cite{kotlinxcoroutines}, which this paper calls the coroutine runtime, and all coroutines share this queue object.
A pointer analysis that analyzes the bodies of the coroutine runtime merges the results of the two coroutines at this queue object, so the taint analysis reports a false positive at the sink of the second coroutine.
In addition, R8 merges dozens of unrelated lambdas into a single class.
A pointer analysis then analyzes the bodies of all merged lambdas for every lambda object, and the analysis of some real-world apps runs out of memory.
\end{sloppypar}

\begin{sloppypar}
Existing work does not solve these problems.
Android taint analyses model the lifecycle and the callbacks of the framework that the device provides~\cite{arzt2014flowdroid,cao2015edgeminer,yang2015callbacks,arzt2016stubdroid}, but these analyses treat the coroutine runtime, which is packaged in the APK, as ordinary library code.
Approaches that over-approximate the effect of a library without analyzing the bodies of the library~\cite{ali2012apponly,ali2013averroes} treat all objects that pass through the library together, so these approaches also merge the objects of different coroutines.
Work on context sensitivity~\cite{kastrinis2013hybrid,smaragdakis2014introspective,jeong2017datadriven,jeon2018tunneling,li2018zipper,tan2021unity,jeon2022returncfa} selects the context elements and the methods that receive contexts, but a shared object such as a queue is a single object at run time, so no context splits the abstract object of the queue.
\end{sloppypar}

\begin{sloppypar}
This paper identifies five challenges that coroutines in release APKs pose to context-sensitive taint analysis (Section~\ref{sec:bg:challenges}) and overcomes the challenges based on two observations.
First, finding taint flows in app code does not require the internal behavior of the coroutine runtime.
Finding these flows requires only knowing, for each object that app code passes to the coroutine runtime, the call whose result returns that object.
The coroutine runtime returns the result of a block to the call that started the block, and delivers an object to another coroutine only through features such as channels.
Second, a coroutine is identified by the coroutine runtime call that started the coroutine, and every suspend function call inside a coroutine belongs to that coroutine.
\end{sloppypar}

\begin{sloppypar}
Based on these observations, we propose a context-sensitive pointer analysis with four components.
The pre-analysis code transformation splits each lambda class merged by R8 into one class per lambda, and splits the spill fields of state machines so that different objects inside one function are not merged.
The coroutine runtime identification finds the classes and methods of the coroutine runtime by the shapes of classes that survive renaming, by the string constants that occur only in the coroutine runtime, and by the property that library code does not refer to app code.
Following the first observation, the boundary model replaces the bodies of the coroutine runtime with rules, and the rules return each object that app code passes to the coroutine runtime only to the call whose result returns that object.
Following the second observation, the coroutine-sensitive context prepends the call site that started each coroutine to the conventional context.
\end{sloppypar}

\begin{sloppypar}
We integrated the four components into a P/Taint-style~\cite{grech2017ptaint} taint analysis and evaluated the resulting analysis on CoroBench, a benchmark of 158 cases built in this work, and on 20 real-world apps from F-Droid~\cite{fdroid}.
On CoroBench, the proposed analysis reduces the false positives of a conventional 1-object-sensitive analysis from 131 to 50 and the false negatives from 26 to 5, which raises the precision from 0.522 to 0.766 and the recall from 0.846 to 0.970.
Lengthening the context of the conventional analysis to 2 does not reduce the false positives.
The conventional analysis runs out of memory on 6 of the 20 real-world apps, whereas the proposed analysis completes on all 20 apps.
The boundary model and the coroutine-sensitive context increase the analysis time of an app by 10\% at the median.
This paper makes the following contributions.
\begin{itemize}
  \item We propose a pre-analysis code transformation that splits merged lambda classes and spill fields without changing the execution semantics, and an identification method that finds the classes and methods of the coroutine runtime in renamed APKs.
  \item We propose a boundary model that prevents the merging between coroutines without analyzing the bodies of the coroutine runtime, and a coroutine-sensitive context that distinguishes different coroutines.
  \item We build CoroBench, a benchmark with ground truth for taint flows through coroutines, evaluate the proposed analysis on CoroBench and on 20 real-world apps, and make the analyzer, CoroBench, and the experimental results publicly available.
\end{itemize}
\end{sloppypar}

\section{Background and Motivation}
\label{sec:bg}

\subsection{Pointer Analysis and Taint Analysis}
\label{sec:bg:pta}

\begin{table}[t]
\centering
\caption{Rules of the context-sensitive pointer analysis.
  Each statement is in a method analyzed in context $c$.}
\label{tab:pta-rules}
\footnotesize
\begin{tabular*}{\linewidth}{@{\extracolsep{\fill}}ll@{}}
\toprule
Statement & Rule \\
\midrule
$i{:}\; x = \textbf{new}\ T$ &
  $(\mathit{Select}_H(c, i), o_i) \in \mathit{pt}(c{:}x)$ \\
$x = y$ &
  $\mathit{pt}(c{:}y) \subseteq \mathit{pt}(c{:}x)$ \\
$x = (T)\, y$ &
  $\{\, (c', o) \in \mathit{pt}(c{:}y) \mid \mathit{type}(o) <: T \,\}
   \subseteq \mathit{pt}(c{:}x)$ \\
$x.f = y$ &
  $\forall (c', o) \in \mathit{pt}(c{:}x):\;
   \mathit{pt}(c{:}y) \subseteq \mathit{pt}(c'{:}o.f)$ \\
$y = x.f$ &
  $\forall (c', o) \in \mathit{pt}(c{:}x):\;
   \mathit{pt}(c'{:}o.f) \subseteq \mathit{pt}(c{:}y)$ \\
$l{:}\; r = x.\mathit{sig}(a_1, \ldots, a_n)$ &
  $\forall (c', o) \in \mathit{pt}(c{:}x):\;
   m' = \mathit{Dispatch}(o, \mathit{sig}),\;
   c_t = \mathit{Select}(c, l, c'{:}o, m'),$ \\
 & $\quad (c', o) \in \mathit{pt}(c_t{:}\mathit{this}_{m'}),\;
   \mathit{pt}(c{:}a_j) \subseteq \mathit{pt}(c_t{:}p_j^{m'}),$ \\
 & $\quad \forall\, \textbf{return}\ x' \in m':\; \mathit{pt}(c_t{:}x') \subseteq \mathit{pt}(c{:}r)$ \\
$l{:}\; r = T.\mathit{sig}(a_1, \ldots, a_n)$ &
  $m' = T.\mathit{sig},\;
   c_t = \mathit{Select}(c, l, \bot, m'),$ \\
 & $\quad \mathit{pt}(c{:}a_j) \subseteq \mathit{pt}(c_t{:}p_j^{m'}),\;
   \forall\, \textbf{return}\ x' \in m':\; \mathit{pt}(c_t{:}x') \subseteq \mathit{pt}(c{:}r)$ \\
\bottomrule
\end{tabular*}
\end{table}

\begin{sloppypar}
Table~\ref{tab:pta-rules} shows the statements of the intermediate representation that our analysis processes and the analysis rule of each statement, which adds inclusion constraints between points-to sets.
In a statement, $x$, $y$, $r$, and $a_j$ are local variables, $T$ is a type, $f$ is an instance field, and $\mathit{sig}$ is a method signature.
An allocation site $i$ names an allocation statement and has the abstract object $o_i$, and a call site $l$ names a call statement.
Each method $m$ has a receiver variable $\mathit{this}_m$ and parameters $p_1^m, \ldots, p_n^m$.
The analysis is a flow-insensitive, Andersen-style~\cite{andersen1994} inclusion-based analysis with the allocation-site abstraction, in which one abstract object represents all objects created at one allocation site.
For a context $c$, $c{:}v$ denotes variable $v$ analyzed in context $c$, and $c_h{:}o$ denotes the abstract object $o$ in heap context $c_h$.
The analysis computes a points-to set $\mathit{pt}(c{:}v)$ for each variable and a points-to set $\mathit{pt}(c_h{:}o.f)$ for each field of each abstract object, and an element $(c', o)$ of a points-to set is the abstract object $c'{:}o$.
$\mathit{type}(o)$ is the type of the objects that the abstract object $o$ represents, $T' <: T$ means that type $T'$ is a subtype of type $T$, and $\mathit{Dispatch}(o, \mathit{sig})$ is the method that is executed when signature $\mathit{sig}$ is invoked on an object that $o$ represents.
Static fields and array elements follow the standard treatment~\cite{lhotak2002spark} and are omitted.
\end{sloppypar}

\begin{sloppypar}
A context is a finite sequence of context elements, and two functions select contexts.
$\mathit{Select}(c, l, c'{:}o, m')$ returns the context in which callee $m'$ is analyzed when call site $l$, analyzed in context $c$, invokes $m'$ on receiver object $c'{:}o$, and a static call passes $\bot$ in place of the receiver object.
$\mathit{Select}_H(c, i)$ returns the heap context of the objects that allocation site $i$ creates in context $c$.
Call-site sensitivity~\cite{sharir1981,shivers1991} defines $\mathit{Select}(c, l, c'{:}o, m') = \mathit{last}_k(c \cdot l)$, where $\mathit{last}_k(\mathit{seq})$ keeps only the last $k$ elements of sequence $\mathit{seq}$ and $\mathit{seq} \cdot e$ appends element $e$ to sequence $\mathit{seq}$.
Object sensitivity~\cite{milanova2005} defines $\mathit{Select}(c, l, c'{:}o, m') = \mathit{last}_k(c' \cdot o)$ for a virtual call, and uses the context $c$ of the caller unchanged for a static call.
Both kinds of context sensitivity define the heap context as $\mathit{Select}_H(c, i) = \mathit{last}_h(c)$.
Our baseline is object sensitivity with $k = 1$ and $h = 1$, because object sensitivity often achieves higher precision than call-site sensitivity at a similar cost for Java programs~\cite{milanova2005,smaragdakis2011}.
\end{sloppypar}

\begin{sloppypar}
Our taint analysis follows P/Taint~\cite{grech2017ptaint}, which formulates taint analysis as a pointer analysis over artificial abstract objects called taint objects.
For each call site $l$ of a source method, P/Taint adds a taint object to the points-to set of the variable that receives the call result, and the rules of Table~\ref{tab:pta-rules} propagate a taint object in the same way as an ordinary object.
When a sensitive argument of a sink method call at call site $l$ points to the taint object created at call site $l'$, P/Taint reports a flow from $l'$ to $l$.
Appendix~\ref{app:taint} gives the rules of P/Taint in our notation.
Consequently, the taint analysis reports a false positive where two objects that are distinct at run time share one abstract object or one points-to set, and misses a flow where the pointer analysis does not connect the variables through which a value passes at run time.
\end{sloppypar}

\subsection{Compiler Transformation of Coroutines}
\label{sec:bg:compile}

\begin{figure}[t]
\centering
\begin{minipage}[t]{0.479\linewidth}
\begin{lstlisting}[language=Kotlin, basicstyle=\ttfamily\scriptsize]
suspend fun load(id: String): String {
  val a = withContext(Dispatchers.IO) { // (*@\textcolor{cmtcolor}{$l_w$}@*)
    download(id) }
  log(id)
  val b = decode(a)
  return a + b }
scope.launch { sink(load(source())) } // A, (*@\textcolor{cmtcolor}{$l_A$}@*)
scope.launch { sink(load(clean())) }  // B, (*@\textcolor{cmtcolor}{$l_B$}@*)
scope.launch {                        // C, (*@\textcolor{cmtcolor}{$l_C$}@*)
  sink(load(source()))                // (*@\textcolor{cmtcolor}{$l_1$}@*)
  sink(load(clean())) }               // (*@\textcolor{cmtcolor}{$l_2$}@*)
scope.launch {                        // D
  val d = async { load(source()) }
  sink(d.await()) }
\end{lstlisting}
\centering\small (a) Kotlin source code
\begin{lstlisting}[language=Java, basicstyle=\ttfamily\scriptsize]
class LoadKt$load$1 extends ContinuationImpl {
  Object L$0;  int label;  Object result;
  Object invokeSuspend(Object $result) {
    result = $result;
    return LoadKt.load(null, this); }
}
class LoadKt$load$a$1 extends SuspendLambda {
  String id;               // { download(id) }
  Continuation create(Object v, Continuation k)
  { return new LoadKt$load$a$1(id, k); }
  Object invokeSuspend(Object $result)
  { return LoadKt.download(id); }
}
\end{lstlisting}
\centering\small (c) Generated classes
\end{minipage}\hfill
\begin{minipage}[t]{0.505\linewidth}
\begin{lstlisting}[language=Java, basicstyle=\ttfamily\scriptsize]
final class LoadKt {
  static Object load(String id, Continuation k) {
    LoadKt$load$1 c = (k instanceof LoadKt$load$1)
        ? (LoadKt$load$1) k : new LoadKt$load$1(k);
    Object $result = c.result;
    String a;
    switch (c.label) {
      case 0:
        c.L$0 = id;                 // spill id
        c.label = 1;
        $result = withContext(Dispatchers.getIO(), (*@\label{line:withctx}@*)
            new LoadKt$load$a$1(id, null), c);
        if ($result == COROUTINE_SUSPENDED)
          return COROUTINE_SUSPENDED;
      case 1:
        id = (String) c.L$0;
        a = (String) $result;
        log(id);
        c.L$0 = a;                  // spill a
        c.label = 2;
        $result = decode(a, c);
        if ($result == COROUTINE_SUSPENDED)
          return COROUTINE_SUSPENDED;
      case 2:
        a = (String) c.L$0;
        return a + (String) $result;
      default: throw new IllegalStateException();
    }
  }
}
\end{lstlisting}
\centering\small (b) Compiled \code{load}
\end{minipage}
\caption{A suspend function \code{load}, the coroutines A, B, C, and D that call \code{load}, and the simplified Java code that the Kotlin compiler generates for \code{load}.}
\label{fig:load}
\end{figure}

\begin{sloppypar}
Figure~\ref{fig:load}(a) shows code that uses Kotlin coroutines.
A suspend function, such as \code{load} and \code{decode}, is a function that can suspend its execution without blocking a thread and resume the execution later.
The block \code{\{ download(id) \}} that \code{load} passes to \code{withContext} is a suspend lambda.
A program starts a coroutine by passing a suspend lambda to a coroutine builder such as \code{launch}, as the coroutines A, B, C, and D do.
A call to a suspend function inside a suspend function is a suspension point, and \code{load} has two suspension points, the call of \code{withContext} and the call of \code{decode}.
In Figure~\ref{fig:load}(a), the method \code{source} is a source method that returns a tainted value, the method \code{clean} returns a clean value, which is a value that is not tainted, and the method \code{sink} is a sink method.
\end{sloppypar}

\begin{sloppypar}
Figure~\ref{fig:load}(b) and Figure~\ref{fig:load}(c) show how the Kotlin compiler translates \code{load}~\cite{elizarov2021coroutines}.
The compiler adds one parameter of type \code{Continuation} to each suspend function, and a continuation represents the code that remains after the call of the suspend function.
The compiler turns the body of \code{load} into a state machine and generates the state machine class \code{LoadKt\$load\$1}, which extends the base class \code{ContinuationImpl} of the Kotlin standard library.
The field \code{label} of a state machine class records the suspension point from which the execution continues.
The spill fields \code{L\$0}, \code{L\$1}, $\ldots$ store the local variables that are live across a suspension point, and the compiler reuses one spill field for different variables.
In Figure~\ref{fig:load}(b), \code{L\$0} stores \code{id} at the first suspension point and \code{a} at the second suspension point.
\end{sloppypar}

\begin{sloppypar}
The execution of \code{load} resumes as follows.
In line~\ref{line:withctx} of Figure~\ref{fig:load}(b), \code{load} passes its state machine object \code{c} to \code{withContext} as the continuation.
When the result of \code{withContext} is ready, the coroutine runtime calls \code{c.resumeWith(result)}.
\code{c.resumeWith} calls \code{c.invokeSuspend}, and \code{c.invokeSuspend} calls \code{load} again with \code{c}.
The re-entered \code{load} jumps to the \code{case} that \code{c.label} selects and receives the result of \code{withContext} in variable \code{\$result}.
Consequently, all suspension points of one suspend function receive their results through the same variable \code{\$result}.
\end{sloppypar}

\begin{sloppypar}
The compiler translates each suspend lambda into a class that extends \code{SuspendLambda}, a subclass of \code{ContinuationImpl}, and the body of the lambda becomes the method \code{invokeSuspend} of that class, as class \code{LoadKt\$load\$a\$1} in Figure~\ref{fig:load}(c) shows.
The compiler also generates the method \code{create} in the lambda class, and \code{create} allocates a copy of the lambda object on which \code{create} is called, together with the captured values.
To execute the lambda, the coroutine runtime calls \code{create} on the lambda object and later calls \code{resumeWith} on the copy, and \code{resumeWith} calls \code{invokeSuspend} of the copy.
\end{sloppypar}

\subsection{Coroutine Runtime}
\label{sec:bg:runtime}

\begin{sloppypar}
The coroutine runtime is a library that is packaged in the APK together with the app.
This paper calls the code written by the app developer app code and the code of the libraries that the app uses library code, so the coroutine runtime is library code.
The coroutine builders \code{launch} and \code{async} start a new coroutine, \code{async} returns a \code{Deferred} object whose method \code{await} returns the result of the new coroutine, as coroutine D in Figure~\ref{fig:load}(a) shows, and \code{withContext} runs a suspend lambda on a given dispatcher and returns the result of the lambda to the caller.
Each coroutine has a \code{CoroutineContext}, which is an immutable map whose elements include the job and the dispatcher of the coroutine.
In this paper, the word ``context'' alone refers only to the context of the pointer analysis, and the Kotlin object is always written as \code{CoroutineContext}.
To resume a coroutine, the coroutine runtime stores the continuation and the result in a task object and adds the task object to the queue of a dispatcher, and a worker thread of the dispatcher later takes the task object from the queue and calls \code{resumeWith} on the stored continuation with the stored result.
One queue receives the task objects of all coroutines that run on the dispatcher.
\end{sloppypar}

\subsection{Transformations of R8}
\label{sec:bg:r8}

\begin{sloppypar}
Release builds are transformed by R8, the default shrinker and optimizer of the Android Gradle Plugin, and this work assumes the analysis of APKs built in release mode.
Five transformations of R8 change the form of coroutine code.
\circnum{1}~Renaming replaces the names of classes, methods, and packages with short names, so the code of the coroutine runtime cannot be recognized by the package name \code{kotlinx.coroutines}.
\circnum{2}~Static class merging merges classes that have only static methods, so a function of the coroutine runtime such as \code{withContext} can end up in the same class as static methods of app code.
\circnum{3}~Inlining places the bodies of library methods inside app methods, so code that accesses internal fields of the coroutine runtime appears inside app methods.
\circnum{4}~Type narrowing replaces the declared type of a parameter with the type of the objects that are actually passed, for example \code{Continuation} with \code{ContinuationImpl}.
\circnum{5}~Lambda class merging merges several lambda classes of the same form into one class, as class \code{k1} in Figure~\ref{fig:tag-split}(a) of Section~\ref{sec:design:tag} shows.
The merged class records which original lambda an object represents in an integer field, which this paper calls the tag field.
The constructor of the merged class stores a tag value in the tag field, and \code{invokeSuspend} of the merged class branches on the tag value to the body of the original lambda.
The capture fields of a merged class hold the captured values of whichever lambda an object represents.
\end{sloppypar}

\subsection{Challenges}
\label{sec:bg:challenges}

\begin{sloppypar}
The code forms described in Sections~\ref{sec:bg:compile} to~\ref{sec:bg:r8} pose five challenges to context-sensitive taint analysis.
\end{sloppypar}

\paragraph{\normalfont\bfseries C1: Contexts do not distinguish coroutines.}
\begin{sloppypar}
Compiler-generated methods consume the context that should distinguish coroutines.
In Figure~\ref{fig:load}(a), coroutine A passes the tainted value that \code{source} returns to \code{load}, and coroutine B passes the clean value that \code{clean} returns to \code{load}.
Assume that \code{download} returns a value derived from its argument \code{id}, so that at run time a tainted value reaches the call of \code{sink} in coroutine A and no tainted value reaches the call of \code{sink} in coroutine B.
The suspend lambda object that \code{load} passes to \code{withContext} is allocated at a single allocation site, in line~\ref{line:withctx} of Figure~\ref{fig:load}(b).
The coroutine runtime calls \code{create} of class \code{LoadKt\$load\$a\$1} on this lambda object.
Under 1-object sensitivity, \code{create} is analyzed in a context that contains only the allocation site of the receiver object, which is this lambda object, so this context is the same for coroutine A and for coroutine B.
The copy that \code{create} allocates is therefore one abstract object for both coroutines, and the capture field \code{id} of the copy receives both the tainted value and the clean value.
Under call-site sensitivity, the last call sites before \code{invokeSuspend} of the lambda lie inside the coroutine runtime and inside compiler-generated methods, and these call sites are identical for all coroutines.
The same merging occurs inside coroutine C, because the compiled \code{load} of Figure~\ref{fig:load}(b) is a static method and object sensitivity therefore analyzes both calls of \code{load} in the context of the caller.
\end{sloppypar}

\paragraph{\normalfont\bfseries C2: The storage of a state machine merges values inside a function.}
\begin{sloppypar}
Because the analysis is flow-insensitive, a spill field that is reused at several suspension points has a single points-to set.
In Figure~\ref{fig:load}(b), the read of \code{c.L\$0} in \code{case 2} therefore yields both \code{id} and \code{a}.
If the analysis follows the resumption path through \code{resumeWith} and \code{invokeSuspend}, the results of \code{withContext} and \code{decode} both flow into the same parameter \code{\$result}.
\end{sloppypar}

\paragraph{\normalfont\bfseries C3: Shared objects inside the coroutine runtime merge the values of all coroutines.}
\begin{sloppypar}
When coroutines A and B each call \code{load}, the results of the two \code{withContext} calls pass through the same dispatcher queue (Section~\ref{sec:bg:runtime}).
If the bodies of the coroutine runtime are analyzed, both results are stored in one field of the queue object, so coroutine B receives the tainted value.
Lengthening the context does not remove this merging, because the queue is a single object at run time and no context splits the abstract object of the queue.
The dispatcher queue is not the only merge point, because the buffers of channels, the tree that links the job of each coroutine to the jobs of its child coroutines, and the operation that combines \code{CoroutineContext} objects carry the values of all coroutines as well.
\end{sloppypar}

\paragraph{\normalfont\bfseries C4: Merged lambda classes keep the analysis from completing.}
\begin{sloppypar}
The single \code{invokeSuspend} of a merged class contains the bodies of all merged lambdas.
In class \code{k1} of Figure~\ref{fig:tag-split}(a), the blocks of coroutines A and B are merged, and a merged class of a real-world app can contain the bodies of dozens of unrelated lambdas.
The analysis does not track which constant the tag field of each object holds, so, for one object of \code{k1}, analyzing \code{invokeSuspend} covers the bodies of all merged lambdas.
The analysis cost thus grows to the product of the number of contexts whose receiver object is an object of \code{k1} and the number of merged lambda bodies.
The precision drops as well, because the body of each lambda reads the capture fields of the merged class and therefore reads the values that the other lambdas captured.
\end{sloppypar}

\paragraph{\normalfont\bfseries C5: The coroutine runtime must be found without names.}
\begin{sloppypar}
Avoiding C3 requires treating the code of the coroutine runtime differently from app code, but the renaming that R8 performs removes the package names of the coroutine runtime.
The form of the code is not a reliable criterion either.
The suspend lambdas of the app and the suspend lambdas of the coroutine runtime both extend \code{SuspendLambda} and have the same form, and inlining and type narrowing change the form of coroutine runtime classes.
Lambda class merging places app lambdas inside coroutine runtime classes, and static class merging places functions of the coroutine runtime inside app classes, so the decision must be made per method.
Classifying app code as the coroutine runtime misses the flows through that code, and classifying the coroutine runtime as app code retains the merging of C3.
\end{sloppypar}

\section{Design}
\label{sec:design}

\subsection{Overview}
\label{sec:design:overview}

\begin{figure}[t]
\centering
\resizebox{\linewidth}{!}{%
\begin{tikzpicture}[
  font=\footnotesize,
  stage/.style={draw, rounded corners=2pt, thick, minimum width=2.9cm,
                minimum height=2.95cm, align=center, anchor=north},
  part/.style={draw, fill=gray!12, text width=2.55cm, minimum height=0.5cm,
               align=center, inner sep=2pt},
  ttl/.style={font=\footnotesize\bfseries, align=center, text width=2.8cm},
  flow/.style={-{Stealth[length=2mm]}, thick}
]
  \node[stage] (s1) at (0,0)     {};
  \node[stage] (s2) at (3.30,0)   {};
  \node[stage] (s3) at (6.60,0)   {};
  \node[stage] (s4) at (9.90,0)   {};
  \node[stage] (s5) at (13.20,0)  {};
  \node[ttl] (t1) at ($(s1.north)+(0,-0.5)$) {Tag\\splitting};
  \node[ttl] (t2) at ($(s2.north)+(0,-0.5)$) {Runtime\\identification};
  \node[ttl] (t3) at ($(s3.north)+(0,-0.5)$) {Per-state field\\splitting};
  \node[ttl] (t4) at ($(s4.north)+(0,-0.5)$) {Pointer\\analysis};
  \node[ttl] (t5) at ($(s5.north)+(0,-0.5)$) {Taint\\analysis};
  \node[part, below=1.05cm of s1.north] (p11) {Tag value sets};
  \node[part, below=3pt of p11] (p12) {Clone classes};
  \node[part, below=3pt of p12] (p13) {Code elimination};
  \node[part, below=1.05cm of s2.north] (p21) {Shape comparison};
  \node[part, below=3pt of p21] (p22) {String comparison};
  \node[part, below=3pt of p22] (p23) {Package rule};
  \node[part, below=1.05cm of s3.north] (p31) {Label values};
  \node[part, below=3pt of p31] (p32) {Field renaming};
  \node[part, below=1.05cm of s4.north] (p41) {Boundary model};
  \node[part, below=3pt of p41] (p42) {Coroutine-sensitive\\context};
  \node[part, below=1.05cm of s5.north] (p51) {P/Taint rules};
  \draw[flow] ($(s1.west)+(-0.75,0)$) -- node[above, font=\scriptsize]{APK} (s1.west);
  \draw[flow] (s1.east) -- (s2.west);
  \draw[flow] (s2.east) -- (s3.west);
  \draw[flow] (s3.east) -- (s4.west);
  \draw[flow] (s4.east) -- node[above, font=\scriptsize]{$\mathit{pt}$} (s5.west);
  \draw[flow] (s5.east) -- node[above, font=\scriptsize, align=center]{taint\\flows} ($(s5.east)+(0.75,0)$);
  \draw[flow] (s2.north) -- ++(0,0.3) -| node[pos=0.25, above, font=\scriptsize]{$\mathbb{K}_{\mathit{base}}$, $\mathbb{M}_{\mathit{op}}$} (s4.north);
  \draw[flow] ($(s3.north)+(0,0.3)$) -- (s3.north);
\end{tikzpicture}}
\caption{Overview of the proposed technique.}
\label{fig:overview}
\end{figure}
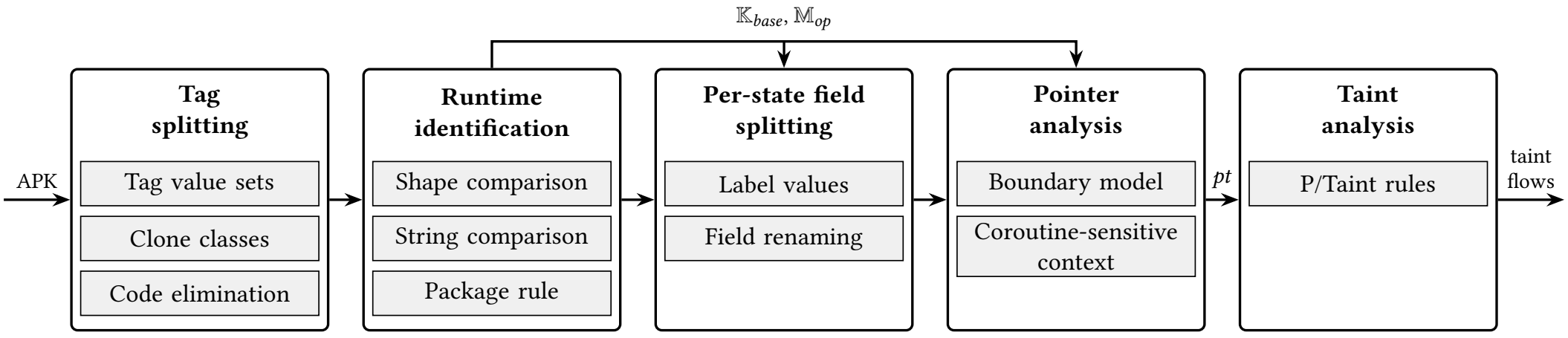

\begin{sloppypar}
Figure~\ref{fig:overview} shows the structure of the proposed analysis, which finds the taint flows through Kotlin coroutines in a release APK.
The stages of the proposed analysis and the challenge of Section~\ref{sec:bg:challenges} that each stage addresses are as follows.
Tag splitting (Section~\ref{sec:design:tag}) splits each lambda class merged by R8 into one class per tag value when the code of the APK is loaded (C4).
The coroutine runtime identification (Section~\ref{sec:design:ident}) computes the set $\mathbb{K}_{\mathit{base}}$, which contains the base classes of state machines, and the set $\mathbb{M}_{\mathit{op}}$, which contains the methods that belong to the coroutine runtime (C5).
Per-state field splitting (Section~\ref{sec:design:spill}) finds the state machine methods with $\mathbb{K}_{\mathit{base}}$ and splits the spill fields (C2).
The pointer analysis is extended with the boundary model (Section~\ref{sec:design:boundary}), which replaces the bodies of the methods in $\mathbb{M}_{\mathit{op}}$ with rules (C3), and with the coroutine-sensitive context (Section~\ref{sec:design:ctx}), which distinguishes coroutines (C1).
The taint analysis applies the P/Taint rules of Section~\ref{sec:bg:pta} unchanged to the points-to sets $\mathit{pt}$ that the extended pointer analysis computes.
\end{sloppypar}

\subsection{Tag Splitting}
\label{sec:design:tag}

\begin{figure}[t]
\centering
\begin{minipage}[b]{0.49\linewidth}
\begin{lstlisting}[basicstyle=\ttfamily\scriptsize, language=Java, numberblanklines=false]
final class k1 extends SuspendLambda {
  final int a;      // tag field
  k1(Continuation k, int a) { ...; this.a = a; }
  Object s(Object $result) {
    switch (this.a) {
      case 0: /* sink(load(source())) */
      case 1: /* sink(load(clean())) */
    }
  }
}

// coroutine A: new k1(k, 0)
// coroutine B: new k1(k, 1)
\end{lstlisting}
\centering\small (a) Before the transformation
\end{minipage}\hfill
\begin{minipage}[b]{0.49\linewidth}
\begin{lstlisting}[basicstyle=\ttfamily\scriptsize, language=Java]
class k1 extends SuspendLambda {
  final int a;
  ...
}
final class k1__t0 extends k1 {
  Object s(Object $result) {
    /* sink(load(source())) */
  }
}
final class k1__t1 extends k1 {
  Object s(Object $result) {
    /* sink(load(clean())) */
  }
}
// coroutine A: new k1__t0(k, 0)
// coroutine B: new k1__t1(k, 1)
\end{lstlisting}
\centering\small (b) After the transformation
\end{minipage}
\caption{Tag splitting of the suspend lambda class \code{k1} into which R8 merged the blocks of coroutines A and B of Figure~\ref{fig:load}(a).
  Method \code{s} is the renamed \code{invokeSuspend}.}
\label{fig:tag-split}
\end{figure}

\begin{sloppypar}
Figure~\ref{fig:tag-split} shows tag splitting for the merged class \code{k1}.
Tag splitting splits a merged class into one clone class per tag value so that each clone class contains the body of only one original lambda.
For a merged class $C$, we first define the set $\mathit{tags}(C)$ of tag values in Eq.~(\ref{eq:tag-values}).
\begin{equation}
  \mathit{tags}(C) = \{\, v \mid i{:}\; x = \textbf{new}\ C,\;
          \text{argument } a_{\iota(C)} \text{ of } x.\mathit{init}(a_1, \ldots, a_n)\text{ is the constant } v \,\}
  \label{eq:tag-values}
\end{equation}
where $\mathit{init}$ is a constructor of $C$, and $\iota(C)$ is the position of the constructor argument that the constructor stores in the tag field of $C$.
We determine $\iota(C)$ from the body of the constructor, because R8 does not always place the tag argument last.
An argument is a constant if the argument is a constant itself or a local variable to which only a constant is assigned.
R8 passes a different tag constant to the constructor at the allocation site of each merged lambda, so $\mathit{tags}(C)$ has one element for each merged lambda.
For each class $C$ with $|\mathit{tags}(C)| \geq 2$ and for each $v \in \mathit{tags}(C)$, tag splitting creates a clone class $C_v$ and applies the three transformations of Eq.~(\ref{eq:tag-split}).
\begin{equation}
  \begin{aligned}
  i{:}\; x = \textbf{new}\ C \;&\Longrightarrow\; i{:}\; x = \textbf{new}\ C_v
    && \text{(}a_{\iota(C)} = v\text{ in } x.\mathit{init}(a_1, \ldots, a_n)\text{)} \\
  y = \mathit{this}.f_{\mathit{tag}}(C) \;&\Longrightarrow\; y = v
    && \text{(in the methods of } C_v\text{)} \\
  \mathbf{switch}\,(v) \;&\Longrightarrow\; \mathbf{goto}\ \mathit{case}_v
    && \text{(in the methods of } C_v\text{)}
  \end{aligned}
  \label{eq:tag-split}
\end{equation}
where $f_{\mathit{tag}}(C)$ is the tag field of $C$, and $\mathit{case}_v$ is the \textbf{case} of tag value $v$.
The clone class $C_v$ is a subclass of $C$ and has no fields of its own, so code in other classes that tests whether an object is an instance of $C$ or that reads a field of $C$ keeps its meaning.
The first transformation turns the objects of allocation site $i$ into objects of $C_v$.
The second and third transformations replace the branch on the tag field in the methods of $C_v$ with a jump to $\mathit{case}_v$, so the \textbf{case}s of the other tag values become unreachable.
Tag splitting then removes the unreachable statements, because a flow-insensitive pointer analysis analyzes all statements of a method regardless of their reachability.
After this removal, \code{invokeSuspend} of $C_v$ contains only the body of the lambda for tag value $v$.
An object-sensitive analysis therefore analyzes the body of one lambda for one object of $C_v$, which removes the cost described in C4, because each lambda body is analyzed only in the contexts of the objects that represent that lambda.
The capture fields remain in $C$, but the body of one lambda no longer reads the objects that another lambda captured, because only the body of the lambda that an object represents is analyzed for that object.
None of the transformations changes the execution semantics of the program.
\end{sloppypar}

\subsection{Coroutine Runtime Identification}
\label{sec:design:ident}

\begin{figure}[t]
\begin{lstlisting}[language=Java, basicstyle=\ttfamily\scriptsize, showstringspaces=false, numbers=none, xleftmargin=0pt]
kind: class    super: *    ifaces: {Executor}
meths: ()String  ()Executor  ()void  (*,Runnable)void  (*,Runnable)void  (int,String)*
       (Runnable)void  <init>()void
flds:  static *  static *
\end{lstlisting}
\caption{Shape of the class \code{q} that results when R8 renames the coroutine runtime class \code{DefaultIoScheduler} of kotlinx-coroutines 1.9.0.
  The original class \code{DefaultIoScheduler} has the same shape.}
\label{fig:shape}
\end{figure}

\begin{sloppypar}
The coroutine runtime identification finds the classes and methods of the coroutine runtime among the classes of the APK.
The identification outputs the set $\mathbb{K}_{\mathit{base}}$, which contains the base classes of state machines and which Section~\ref{sec:design:spill} uses, and the set $\mathbb{M}_{\mathit{op}}$, which contains the methods whose bodies the boundary model of Section~\ref{sec:design:boundary} replaces with rules.
Because R8 removes the names of the coroutine runtime (C5), the identification relies on three properties that R8 preserves, namely the shape of a class, the string constants that occur only in the coroutine runtime, and the property that library code does not refer to app code.
\end{sloppypar}

\begin{sloppypar}
R8 renames the packages, the classes, the fields, and most methods of the coroutine runtime, but R8 cannot rename framework classes, which are the classes that the Android device provides and that the APK does not contain, such as \code{Executor}, \code{Runnable}, and \code{String}.
For example, R8 renames the coroutine runtime class \code{DefaultIoScheduler}, which implements \code{Dispatchers.IO}, to a class with a short name such as \code{q}.
We therefore define the shape of a class $C$ in Eq.~(\ref{eq:shape}).
\begin{equation}
  \mathit{shape}(C) = (\mathit{kind}(C),\; \mathit{super}(C),\; \mathit{ifaces}(C),\; \mathit{meths}(C),\; \mathit{flds}(C))
  \label{eq:shape}
\end{equation}
where $\mathit{kind}(C)$ indicates whether $C$ is a class or an interface, $\mathit{super}(C)$ is the name of the superclass of $C$ if the superclass is a framework class and the symbol $\ast$ otherwise, and $\mathit{ifaces}(C)$ is the set of framework interfaces that $C$ implements.
$\mathit{meths}(C)$ is the multiset of the method descriptors of $C$, where a method descriptor consists of the parameter types and the return type of a method without the method name, and $\mathit{flds}(C)$ is the multiset of the field types of $C$.
In $\mathit{meths}(C)$ and $\mathit{flds}(C)$, the types of framework classes and the primitive types keep their names, every other class type is replaced with the symbol $\ast$, and static members and constructors are marked as such.
Figure~\ref{fig:shape} shows the shape of class \code{q}.
\end{sloppypar}

\begin{sloppypar}
We compare the shape of each class in the APK with the shapes of the library classes $\mathit{Lib} = \mathit{Lib}_{\mathit{rt}} \cup \mathit{Lib}_{\mathit{sup}} \cup \mathit{Lib}_{\mathit{std}}$.
$\mathit{Lib}_{\mathit{rt}}$ is the set of classes of the coroutine runtime library.
$\mathit{Lib}_{\mathit{sup}}$ is the set of classes of the package \code{kotlin.coroutines} of the Kotlin standard library, which this paper calls coroutine support classes and which include the interfaces of continuations and of \code{CoroutineContext} and the base classes of state machines.
$\mathit{Lib}_{\mathit{std}}$ is the set of the remaining classes of the Kotlin standard library.
R8 removes unused members, so we compare shapes by the ratio of the members in an APK class that also occur in a library class, as in Eq.~(\ref{eq:match}).
\begin{equation}
  \begin{aligned}
  \mathit{best}(C) \;&=\; \mathop{\arg\max}_{L \in \mathit{Lib},\; \mathit{Match}(C, L)}\; \mathit{score}(C, L) \\
  \mathit{Match}(C, L) \;&\iff\; \big( \mathit{kind}(C) = \mathit{kind}(L) \big) \;\wedge\; \big( \mathit{super}(C) = \mathit{super}(L) \big) \\
    &\qquad\;\wedge\; \big( \mathit{ifaces}(C) \subseteq \mathit{ifaces}(L) \big) \;\wedge\; \big( \mathit{cov}(\mathit{meths}(C), \mathit{meths}(L)) \geq \theta_{\mathit{cov}} \big) \\
    &\qquad\;\wedge\; \big( \mathit{cov}(\mathit{flds}(C), \mathit{flds}(L)) \geq \theta_{\mathit{cov}} \big)
  \end{aligned}
  \label{eq:match}
\end{equation}
where $\mathit{Match}(C, L)$ means that the shape of $C$ matches the shape of $L$, $\mathit{cov}(S, S') = |S \cap S'| / |S|$ is the ratio of the elements in multiset $S$ that also occur in multiset $S'$, and $\theta_{\mathit{cov}}$ is the lower bound of this ratio.
The score $\mathit{score}(C, L) = \mathit{cov}(\mathit{meths}(C), \mathit{meths}(L)) + \mathit{cov}(\mathit{flds}(C), \mathit{flds}(L))$ is the sum of the two ratios, and $\mathit{best}(C)$ is the library class with the highest score among the library classes $L$ with $\mathit{Match}(C, L)$, or $\bot$ if no library class $L$ satisfies $\mathit{Match}(C, L)$.
\end{sloppypar}

\begin{sloppypar}
A matching shape alone does not identify a class of the coroutine runtime, because the suspend lambdas of the app and the suspend lambdas of the coroutine runtime have the same shape (C5).
We therefore accept only a class that satisfies $\mathit{Rt}_{\mathit{cls}}$ as evidence of the coroutine runtime, and Eq.~(\ref{eq:class-preds}) defines $\mathit{Rt}_{\mathit{cls}}$ by two conditions that the suspend lambdas of the app rarely satisfy.
\begin{equation}
  \begin{aligned}
  \mathit{Rt}_{\mathit{cls}}(C) &\iff \mathit{Id}(C) \;\vee\; \mathit{Str}(C) \\
  \mathit{Id}(C) &\iff \big( \mathit{Sim}(C) \big) \;\wedge\; \big( |\mathit{meths}(C)| \geq \theta_{\mathit{size}} \big) \;\wedge\; \big( \mathit{score}(C, \mathit{best}(C)) \geq \theta_{\mathit{score}} \big) \\
    &\phantom{{}\iff{}} \wedge\; \big( \forall L \in \mathit{Lib}_{\mathit{std}}.\; \mathit{score}(C, L) < \mathit{score}(C, \mathit{best}(C)) \big) \\
  \mathit{Str}(C) &\iff \text{the code of } C \text{ contains a string constant in } \Sigma_{\mathit{rt}} \\
  \mathit{Sim}(C) &\iff \mathit{best}(C) \in \mathit{Lib}_{\mathit{rt}}
  \end{aligned}
  \label{eq:class-preds}
\end{equation}
where $\mathit{Rt}_{\mathit{cls}}(C)$ means that $C$ by itself shows that it is a class of the coroutine runtime, and $\mathit{Sim}(C)$ means that $C$ has the shape of a coroutine runtime class.
$\mathit{Id}(C)$ means that $C$ is an identifying class, that is, $C$ satisfies $\mathit{Sim}$, has at least $\theta_{\mathit{size}}$ methods, has a score of at least $\theta_{\mathit{score}}$ with $\mathit{best}(C)$, and does not have the same score with any class in $\mathit{Lib}_{\mathit{std}}$.
$\mathit{Str}(C)$ uses the fact that R8 does not change string constants.
$\Sigma_{\mathit{rt}}$ is the set of the string constants, such as error messages, that occur in $\mathit{Lib}_{\mathit{rt}}$ and that occur neither in the Kotlin standard library nor in other libraries.
Class \code{q} of Figure~\ref{fig:shape} satisfies $\mathit{Str}$ because method \code{toString} of \code{q} returns the string \code{"Dispatchers.IO"}, which belongs to $\Sigma_{\mathit{rt}}$.
\end{sloppypar}

\begin{algorithm}[t]
\caption{Coroutine runtime identification}
\label{alg:ident}
\footnotesize
\begin{algorithmic}[1]
\Require classes $\mathbb{K}$ of the APK, entry classes $\mathbb{K}_{\mathit{entry}}$,
         library classes $\mathit{Lib}_{\mathit{rt}}, \mathit{Lib}_{\mathit{sup}}, \mathit{Lib}_{\mathit{std}}$, strings $\Sigma_{\mathit{rt}}$
\Ensure base classes $\mathbb{K}_{\mathit{base}}$ of the state machines, runtime methods $\mathbb{M}_{\mathit{op}}$
\State compute $\mathit{best}(C)$, $\mathit{Sim}(C)$, $\mathit{Id}(C)$, $\mathit{Str}(C)$ for all $C \in \mathbb{K}$ \label{ln:id-match}
\State compute the set $\mathbb{A}$ of app classes \label{ln:id-app}
\State $\mathbb{K}_{\mathit{rt}} \gets \{ C \notin \mathbb{A} \mid \mathit{Rt}_{\mathit{pkg}}(\mathit{pkg}(C)) \vee \mathit{Rt}_{\mathit{cls}}(C) \}$ \label{ln:id-seed}
\State move from $\mathbb{A}$ to $\mathbb{K}_{\mathit{rt}}$ each $C \notin \mathbb{K}_{\mathit{entry}}$ with $\mathit{Rt}_{\mathit{pkg}}(\mathit{pkg}(C))$
       that has a constructor and that tag splitting did not divide \label{ln:id-pkg}
\Repeat \label{ln:id-r1}
  \State add to $\mathbb{K}_{\mathit{rt}}$ each $C \notin \mathbb{K}_{\mathit{entry}}$ with $\mathit{best}(C) \in \mathit{Lib}_{\mathit{rt}} \cup \{\bot\}$
         whose referrers are nonempty and all in $\mathbb{K}_{\mathit{rt}}$
\Until{$\mathbb{K}_{\mathit{rt}}$ does not change} \label{ln:id-r1-end}
\Repeat \label{ln:id-r2}
  \State add to $\mathbb{K}_{\mathit{rt}}$ each $C \notin \mathbb{K}_{\mathit{entry}}$ with $\mathit{Rt}_{\mathit{pkg}}(\mathit{pkg}(C))$
         that a class in $\mathbb{K}_{\mathit{rt}}$ refers to
\Until{$\mathbb{K}_{\mathit{rt}}$ does not change} \label{ln:id-r2-end}
\Repeat \label{ln:id-r3}
  \State add to $\mathbb{K}_{\mathit{rt}}$ all classes of each package $P$ with $P \cap \mathbb{A} = \emptyset$,
         some $C \in P$ with $\mathit{Sim}(C)$, and every class of $P$ referring to $\mathbb{K}_{\mathit{rt}}$
\Until{$\mathbb{K}_{\mathit{rt}}$ does not change} \label{ln:id-r3-end}
\Repeat \label{ln:id-r4}
  \State add to $\mathbb{K}_{\mathit{rt}}$ each $C \notin \mathbb{A} \cup \mathbb{K}_{\mathit{entry}}$ with $\mathit{best}(C) \in \mathit{Lib}_{\mathit{rt}} \cup \{\bot\}$
         whose superclass is in $\mathbb{K}_{\mathit{rt}}$ and that a class in $\mathbb{K}_{\mathit{rt}}$ refers to
\Until{$\mathbb{K}_{\mathit{rt}}$ does not change} \label{ln:id-r4-end}
\State $\mathbb{K}_{\mathit{base}} \gets$ the base classes found by structure;\; $\mathbb{K}_{\mathit{core}} \gets$ $\mathbb{K}_{\mathit{base}}$ and the coroutine support classes \label{ln:id-base}
\State $\mathbb{M}_{\mathit{op}} \gets \{ m \mid \mathit{cls}(m) \in \mathbb{K}_{\mathit{rt}} \cup \mathbb{K}_{\mathit{core}} \} \cup \mathbb{M}_{\mathit{mv}}$ \label{ln:id-methods}
\State \Return $\mathbb{K}_{\mathit{base}}, \mathbb{M}_{\mathit{op}}$
\end{algorithmic}
\end{algorithm}

\begin{sloppypar}
Only some classes of the coroutine runtime satisfy $\mathit{Rt}_{\mathit{cls}}$, because a class with few members or without a string constant in $\Sigma_{\mathit{rt}}$ satisfies neither $\mathit{Id}$ nor $\mathit{Str}$.
Algorithm~\ref{alg:ident} shows the procedure that starts from the classes that satisfy $\mathit{Rt}_{\mathit{cls}}$ and finds the remaining classes of the coroutine runtime to compute the outputs $\mathbb{K}_{\mathit{base}}$ and $\mathbb{M}_{\mathit{op}}$.
Appendix~\ref{app:ident} gives the formal definitions of the sets and predicates that Algorithm~\ref{alg:ident} uses.
Line~\ref{ln:id-match} computes the predicates of Eq.~(\ref{eq:class-preds}) for every class.
Line~\ref{ln:id-app} computes the set $\mathbb{A}$ of app classes.
Starting from the classes $\mathbb{K}_{\mathit{entry}}$ that declare entry methods, such as the lifecycle callbacks of activities, line~\ref{ln:id-app} repeatedly adds to $\mathbb{A}$ the classes that refer to a class in $\mathbb{A}$, because library code does not refer to app code.
Line~\ref{ln:id-app} does not add a class whose shape matches a library class or a class that the compiler or R8 generated (called a synthetic class), because R8 merges app code into such a class, so the class refers to app classes without being an app class.
$\mathit{pkg}(C)$ is the package of class $C$, $\mathit{cls}(m)$ is the class that declares method $m$, and $\mathit{Rt}_{\mathit{pkg}}(P)$ means that package $P$ is a coroutine runtime package.
$\mathit{Rt}_{\mathit{pkg}}(P)$ holds if more than half of the classes of $P$ are outside $\mathbb{A}$, at least a ratio $\theta_{\mathit{pkg}}$ of the classes outside $\mathbb{A}$ satisfy $\mathit{Sim}$, and at least one of the classes outside $\mathbb{A}$ satisfies $\mathit{Rt}_{\mathit{cls}}$.
This predicate uses the fact that R8 keeps the classes of one original package together in one renamed package, unless R8 is configured to move all classes into a single package.
Line~\ref{ln:id-seed} takes the classes outside $\mathbb{A}$ that are in a coroutine runtime package or satisfy $\mathit{Rt}_{\mathit{cls}}$ as the initial set $\mathbb{K}_{\mathit{rt}}$ of coroutine runtime classes.
Line~\ref{ln:id-pkg} moves from $\mathbb{A}$ to $\mathbb{K}_{\mathit{rt}}$ the classes of coroutine runtime packages, because such a class enters $\mathbb{A}$ only by referring to a class into which R8 merged app code.
Lines~\ref{ln:id-r1}--\ref{ln:id-r4-end} extend $\mathbb{K}_{\mathit{rt}}$ with four rules.
The four rules add, in order, a class that only classes in $\mathbb{K}_{\mathit{rt}}$ refer to, a class of a coroutine runtime package that a class in $\mathbb{K}_{\mathit{rt}}$ refers to, every class of a package that has no app class and whose classes all refer to $\mathbb{K}_{\mathit{rt}}$, and a class that extends a class in $\mathbb{K}_{\mathit{rt}}$ and that a class in $\mathbb{K}_{\mathit{rt}}$ refers to.
Line~\ref{ln:id-base} finds by structure the set $\mathbb{K}_{\mathit{base}}$ of the abstract classes that implement the continuation interface, such as \code{ContinuationImpl} and \code{SuspendLambda}, and builds the set $\mathbb{K}_{\mathit{core}}$ from the classes in $\mathbb{K}_{\mathit{base}}$ and the coroutine support classes that refer to the types of continuations or of \code{CoroutineContext} (Appendix~\ref{app:ident}).
Line~\ref{ln:id-methods} collects in $\mathbb{M}_{\mathit{op}}$ every method that a class in $\mathbb{K}_{\mathit{rt}} \cup \mathbb{K}_{\mathit{core}}$ declares, together with the set $\mathbb{M}_{\mathit{mv}}$, which contains the static methods that static class merging by R8 moved from the coroutine runtime into app classes, such as \code{withContext}.
A static method belongs to $\mathbb{M}_{\mathit{mv}}$ if the parameter types and the return type of the method match a static function of the coroutine runtime, and the method refers to a class related to coroutines and refers to no app class.
\end{sloppypar}

\subsection{Per-State Field Splitting}
\label{sec:design:spill}

\begin{figure}[t]
\centering
\begin{minipage}[b]{0.49\linewidth}
\begin{lstlisting}[basicstyle=\ttfamily\scriptsize, language=Java]
switch (c.label) {
  case 0:
    c.L$0 = id;  c.label = 1;
    $result = BuildersKt.withContext(...);
    ...
  case 1:
    id = (String) c.L$0;
    a = (String) $result;
    log(id);
    c.L$0 = a;   c.label = 2;
    $result = decode(a, c);
    ...
  case 2:
    a = (String) c.L$0;
    return a + (String) $result;
}
\end{lstlisting}
\centering\small (a) Before the transformation
\end{minipage}\hfill
\begin{minipage}[b]{0.49\linewidth}
\begin{lstlisting}[basicstyle=\ttfamily\scriptsize, language=Java]
switch (c.label) {
  case 0:
    c.L$0@1 = id;  c.label = 1;
    $result = BuildersKt.withContext(...);
    ...
  case 1:
    id = (String) c.L$0@1;
    a = (String) $result;
    log(id);
    c.L$0@2 = a;   c.label = 2;
    $result = decode(a, c);
    ...
  case 2:
    a = (String) c.L$0@2;
    return a + (String) $result;
}
\end{lstlisting}
\centering\small (b) After the transformation
\end{minipage}
\caption{Per-state field splitting of \code{load} in Figure~\ref{fig:load}(b).}
\label{fig:state-split}
\end{figure}

\begin{algorithm}[t]
\caption{Per-state field splitting}
\label{alg:state-split}
\footnotesize
\begin{algorithmic}[1]
\Require state machine method $m$, base classes $\mathbb{K}_{\mathit{base}}$ of the state machines
\Ensure method $m$ with split spill fields
\State $\kappa \gets$ the variable of $m$ whose class extends a class in $\mathbb{K}_{\mathit{base}}$
       and has an integer field that is stored, read, and switched on with two or more cases
       \label{ln:ss-cont}
\If{no such $\kappa$ exists} \Return $m$ \EndIf
\State $\mathit{Acc} \gets \emptyset$;\; $\mathit{Unsplit} \gets \emptyset$ \Comment{accesses with label values; unsplittable fields}
\ForAll{statement $s$ of $m$ accessing a reference field $f$ of $\kappa$} \label{ln:ss-loop1}
  \State $n \gets \mathit{state}(s)$
  \If{$n$ is undefined} $\mathit{Unsplit} \gets \mathit{Unsplit} \cup \{f\}$
  \Else\ $\mathit{Acc} \gets \mathit{Acc} \cup \{(s, f, n)\}$ \label{ln:ss-loop1-end}
  \EndIf
\EndFor
\ForAll{$(s, f, n) \in \mathit{Acc}$} \label{ln:ss-loop2}
  \If{$f \notin \mathit{Unsplit}$ \textbf{and} no method other than $m$ accesses $f$}
    \State replace $f$ in $s$ with $f@n$ \label{ln:ss-loop2-end}
  \EndIf
\EndFor
\State \Return $m$
\end{algorithmic}
\end{algorithm}

\begin{sloppypar}
Per-state field splitting modifies the intermediate representation after the coroutine runtime identification and before the pointer analysis.
Figure~\ref{fig:state-split} shows per-state field splitting for \code{load} of Figure~\ref{fig:load}(b).
In Figure~\ref{fig:state-split}(a), the spill field \code{L\$0} stores the object of parameter \code{id} before the first suspension point and the object of \code{a}, which \code{withContext} returns, before the second suspension point.
A flow-insensitive pointer analysis therefore obtains both objects at each read of \code{L\$0} (C2).
Per-state field splitting splits a spill field $f$ into one field $f@n$ for each \code{label} value $n$.
For a state machine method $m$, let $\kappa$ be the variable that holds the continuation.
For a write $s{:}\; \kappa.f = y$ and a read $s{:}\; y = \kappa.f$ in $m$, where $s$ names the statement, we define the \code{label} value $\mathit{state}(s)$ of the access in Eq.~(\ref{eq:label-write}).
\begin{equation}
  \mathit{state}(s) = n \;\iff\;
  \begin{cases}
    \kappa.\mathtt{label} = n \text{ follows } s \text{ without a branch} & \text{if $s$ is a write} \\
    s \text{ is in the straight-line code of } \mathbf{case}\ n & \text{if $s$ is a read}
  \end{cases}
  \label{eq:label-write}
\end{equation}
Per-state field splitting replaces the field $f$ in each such statement $s$ with $f@\mathit{state}(s)$.
In Figure~\ref{fig:state-split}(b), the write of \code{id} is followed by \code{label = 1} and becomes a write of \code{L\$0@1}, the write of \code{a} is followed by \code{label = 2} and becomes a write of \code{L\$0@2}, and the reads in \code{case 1} and \code{case 2} read \code{L\$0@1} and \code{L\$0@2}, respectively.
Algorithm~\ref{alg:state-split} shows the procedure of per-state field splitting, and Appendix~\ref{app:split} describes the details of each step.
Line~\ref{ln:ss-cont} finds $\kappa$ (\code{c} in Figure~\ref{fig:state-split}) as a variable whose class extends a class in $\mathbb{K}_{\mathit{base}}$ and has an integer field that is stored, read, and branched on, which is the \code{label} field.
Lines~\ref{ln:ss-loop1}--\ref{ln:ss-loop1-end} determine the \code{label} value of every access to a reference field of $\kappa$, and collect in $\mathit{Unsplit}$ the fields that have an access without a defined \code{label} value.
Lines~\ref{ln:ss-loop2}--\ref{ln:ss-loop2-end} split a field only if the field is not in $\mathit{Unsplit}$ and no method other than $m$ accesses the field.
Under these two conditions, every read of a split field is paired with the writes that have the same \code{label} value, so the transformation does not change the execution semantics.
\end{sloppypar}

\begin{sloppypar}
An intermediate representation that uses the registers of the bytecode as its local variables~\cite{bartel2012dexpler}, as our intermediate representation does, holds different source variables in one local variable, because the compiler reuses one register for different source variables.
Because a state machine method contains the code of all states, a flow-insensitive pointer analysis merges in one register the object that \code{case 1} reads from a spill field and the object that arrives from \code{case 0} without suspension, which cancels the effect of per-state field splitting.
We therefore also apply register splitting, which creates a new variable for each definition of a register as static single assignment form does, and Appendix~\ref{app:split} describes this transformation.
\end{sloppypar}

\subsection{Boundary Model}
\label{sec:design:boundary}

\begin{figure}[t]
\centering
\begin{lstlisting}[language=Kotlin, basicstyle=\ttfamily\scriptsize]
val name = CoroutineName(source())        // (*@\textcolor{cmtcolor}{$t_1 \in \mathit{pt}(\mathit{XP}(o_n))$}@*)(*@\label{line:bd-name}@*)
scope.launch(name) {                      // (*@\textcolor{cmtcolor}{$\mathit{pt}(\mathit{CP}(o_s)) \cup \{o_n\} \subseteq \mathit{pt}(\mathit{CP}(\mathit{ph}_2))$}@*)(*@\label{line:bd-launch}@*)
  val d = async { load(source()) }        // (*@\textcolor{cmtcolor}{$\mathit{pt}(\mathit{CP}(\mathit{ph}_2)) \subseteq \mathit{pt}(\mathit{CP}(\mathit{ph}_3))$}@*), (*@\textcolor{cmtcolor}{$t_3 \in \mathit{pt}(\mathit{XP}(\mathit{ph}_3))$}@*)(*@\label{line:bd-async}@*)
  sink(d.await())                         // the argument receives (*@\textcolor{cmtcolor}{$\mathit{pt}(\mathit{XP}(\mathit{ph}_3))$}@*)(*@\label{line:bd-await}@*)
  val n = coroutineContext[CoroutineName] // (*@\textcolor{cmtcolor}{$o_n \in \mathit{pt}(\mathtt{n})$}@*), read from (*@\textcolor{cmtcolor}{$\mathit{pt}(\mathit{CP}(\mathit{ph}_2))$}@*)(*@\label{line:bd-ctx}@*)
  sink(n!!.name) }                        // the argument receives (*@\textcolor{cmtcolor}{$\mathit{pt}(\mathit{XP}(o_n))$}@*)(*@\label{line:bd-sink}@*)
\end{lstlisting}
\caption{Exchange points and context points for an example coroutine.
  $t_1$ and $t_3$ are the taint objects of the calls of \code{source} in lines~\ref{line:bd-name} and~\ref{line:bd-async}, $o_n$ is the \code{CoroutineName} object, $o_s$ is the scope object, $\mathit{ph}_2$ and $\mathit{ph}_3$ are the placeholder objects of the calls in lines~\ref{line:bd-launch} and~\ref{line:bd-async}, and heap contexts are omitted.}
\label{fig:boundary}
\end{figure}

\begin{sloppypar}
The boundary model replaces the bodies of the methods in $\mathbb{M}_{\mathit{op}}$ with rules, so the pointer analysis does not have to analyze these bodies.
The pointer analysis applies the rules at each call from app code to a method in $\mathbb{M}_{\mathit{op}}$, and the rules describe only how objects enter and leave the coroutine runtime at that call.
The rules keep these objects in abstract objects that are distinguished per call site and per calling context, so the objects of different coroutines do not meet at a shared object such as the dispatcher queue described in C3.
\end{sloppypar}

\begin{sloppypar}
This paper calls an object whose fields the pointer analysis does not track an opaque object, and Eq.~(\ref{eq:opaque-obj}) defines the set $\mathbb{O}_{\mathit{op}}$ of opaque objects.
\begin{equation}
  \mathbb{O}_{\mathit{op}} = \mathbb{O}_W \cup \{\, o \in \mathbb{O} \mid \mathit{type}(o) \in \mathbb{K}_{\mathit{rt}} \cup \mathbb{K}_{\mathit{core}} \,\}
  \label{eq:opaque-obj}
\end{equation}
where $\mathbb{O}$ is the set of the abstract objects of the allocation sites and $\mathbb{O}_W$ is the set of placeholder objects.
A placeholder object $\mathit{ph}_l$ represents the objects that the coroutine runtime method called at call site $l$ creates, because the allocation sites of these objects are not visible to the pointer analysis, which skips the bodies of the coroutine runtime because of the boundary model.
For example, a placeholder object represents the \code{Deferred} object \code{d} that \code{async} returns in coroutine D of Figure~\ref{fig:load}(a).
The second kind of opaque object is an object of a class in $\mathbb{K}_{\mathit{rt}} \cup \mathbb{K}_{\mathit{core}}$ that app code allocates, such as a \code{CoroutineName} object or an object whose allocation statement R8 inlined into app code.
\end{sloppypar}

\begin{sloppypar}
Every opaque object $c_h{:}o$, which is an element $o$ of $\mathbb{O}_{\mathit{op}}$ with a heap context $c_h$, has two summary fields, the exchange point $\mathit{XP}(c_h{:}o)$ and the context point $\mathit{CP}(c_h{:}o)$, and the pointer analysis computes a points-to set for each summary field.
$\mathit{pt}(\mathit{XP}(c_h{:}o))$ is the set of the objects that pass through the opaque object as values, which are the objects that app code passes to the coroutine runtime and the objects that the coroutine runtime returns to app code.
$\mathit{pt}(\mathit{CP}(c_h{:}o))$ is the set of the objects that form the \code{CoroutineContext} of the opaque object, which are the elements such as a job, an exception handler, and a \code{CoroutineName}.
The two summary fields are separate, because an element of a \code{CoroutineContext} is not a value that a call returns but a setting that the code inside a coroutine reads.
An object whose class extends a class in $\mathbb{K}_{\mathit{rt}} \cup \mathbb{K}_{\mathit{core}}$, such as \code{c} in Figure~\ref{fig:load}(b), also has a context point.
\end{sloppypar}

\begin{sloppypar}
The rules of the boundary model are applied to a static call $l{:}\; r = T.\mathit{sig}(a_1, \ldots, a_n)$ whose callee $T.\mathit{sig}$ is in $\mathbb{M}_{\mathit{op}}$, and to a virtual call $l{:}\; r = x.\mathit{sig}(a_1, \ldots, a_n)$ for each receiver object $c'{:}o$ that is a placeholder object or whose callee $\mathit{Dispatch}(o, \mathit{sig})$ is in $\mathbb{M}_{\mathit{op}}$.
For such a call $l$ analyzed in context $c$, Eq.~(\ref{eq:exchange}) defines the set $\mathit{XPs}(c, l)$ of the exchange points that the call uses.
\begin{equation}
  \mathit{XPs}(c, l) =
  \begin{cases}
    \{\, \mathit{XP}(c'{:}o) \mid (c', o) \in \mathit{pt}(c{:}x), o \in \mathbb{O}_W \vee \mathit{Dispatch}(o, \mathit{sig}) \in \mathbb{M}_{\mathit{op}} \,\} & \text{(virtual call)} \\
    \{\, \mathit{XP}(c{:}\mathit{ph}_l) \,\} & \text{(static call)}
  \end{cases}
  \label{eq:exchange}
\end{equation}
A virtual call uses the exchange points of its receiver objects.
A static call has no receiver object, so the boundary model creates the placeholder object $\mathit{ph}_l$ of call site $l$ with the calling context $c$ as the heap context and uses the exchange point of this placeholder object.
This placeholder object represents the coroutine object that the coroutine runtime creates internally for the call.
For example, because \code{withContext} is a static method, the call at call site $l_w$ in line~\ref{line:withctx} of Figure~\ref{fig:load}(b) uses $\mathit{XP}(c_A{:}\mathit{ph}_{l_w})$ for coroutine A and $\mathit{XP}(c_B{:}\mathit{ph}_{l_w})$ for coroutine B.
The coroutine-sensitive context of Section~\ref{sec:design:ctx} analyzes \code{load} of coroutine A and \code{load} of coroutine B in the different contexts $c_A$ and $c_B$, so the two exchange points differ and the results of the two coroutines are not merged.
\end{sloppypar}

\begin{sloppypar}
Figure~\ref{fig:boundary} shows an example coroutine and how the boundary model updates the two points-to sets at each line, where \code{scope}, \code{load}, \code{source}, and \code{sink} are the same as in Figure~\ref{fig:load}(a).
In line~\ref{line:bd-name}, app code allocates the \code{CoroutineName} object $o_n$, which is an element of a \code{CoroutineContext}, and the tainted name is stored in the exchange point of $o_n$.
In line~\ref{line:bd-launch}, \code{launch} receives the scope and \code{name} as the \code{CoroutineContext} of the new coroutine, so the context point of the placeholder object $\mathit{ph}_2$ of this call receives the objects in the context point of the scope and the element $o_n$.
In line~\ref{line:bd-async}, \code{async} starts a child coroutine in the scope $\mathit{ph}_2$ of the coroutine that line~\ref{line:bd-launch} starts, so the context point of $\mathit{ph}_3$ inherits the objects in the context point of $\mathit{ph}_2$, whereas the result of the block is stored in the exchange point of $\mathit{ph}_3$, from which \code{d.await()} in line~\ref{line:bd-await} loads it.
In line~\ref{line:bd-ctx}, \code{coroutineContext} returns the objects in the context point of $\mathit{ph}_2$, so \code{n} points to $o_n$, and line~\ref{line:bd-sink} loads the tainted name from the exchange point of $o_n$.
The element $o_n$ thus reaches line~\ref{line:bd-ctx} only through context points, and the result of \code{load} reaches line~\ref{line:bd-await} only through an exchange point.
\end{sloppypar}

\begin{table}[t]
\centering
\caption{Rules of the boundary model.
  When a call $l$ analyzed in context $c$ is a call to which the rules of the boundary model are applied,
  each rule is applied to every $X \in \mathit{XPs}(c, l)$ and to every $(c', o) \in \mathit{pt}(c{:}a_j)$ of every argument $a_j$.
  The second $\mathit{loc}$ rule is applied only if $T_j$ is not a continuation type, and the context rule is applied to every receiver object $c'{:}o$ of a call whose signature returns a \code{CoroutineContext}.}
\label{tab:boundary-rules}
\footnotesize
\begin{tabular*}{\linewidth}{@{\extracolsep{\fill}}lll@{}}
\toprule
Role & Argument object & Rule \\
\midrule
$\mathit{loc}$ & Holder of a \code{CoroutineContext} &
  $\mathit{pt}(\mathit{CP}(c'{:}o)) \subseteq \mathit{pt}(\mathit{CP}(c{:}\mathit{ph}_l)),$ \\
 & & $(c', o) \in \mathit{pt}(\mathit{CP}(c{:}\mathit{ph}_l))$ if $o \notin \mathbb{O}_W$ \\
$\mathit{cb}$ & Callback &
  $m'' = \mathit{Dispatch}(o, \mathit{sig}''),\; c_t = \mathit{Select}(c, l, c'{:}o, m''),$ \\
 & & $(c', o) \in \mathit{pt}(c_t{:}\mathit{this}_{m''}),\;
   \mathit{pt}(X) \subseteq \mathit{pt}(c_t{:}p_{j'}^{m''}),$ \\
 & & $\forall\, \textbf{return}\ x' \in m'':\; \mathit{pt}(c_t{:}x') \subseteq \mathit{pt}(X)$ \\
$\mathit{obj}$ & Coroutine runtime object &
  $\mathit{pt}(\mathit{XP}(c'{:}o)) \subseteq \mathit{pt}(X),\;
   \mathit{Takes}(T_j) \Rightarrow \mathit{pt}(X) \subseteq \mathit{pt}(\mathit{XP}(c'{:}o))$ \\
$\mathit{val}$ & Stored and returned value &
  $(c', o) \in \mathit{pt}(X)$ \\
\midrule
Result & & $\mathit{pt}(X) \subseteq \mathit{pt}(c{:}r)$ \\
Context & & $\mathit{pt}(\mathit{CP}(c'{:}o)) \subseteq \mathit{pt}(c{:}r)$ \\
\bottomrule
\end{tabular*}
\end{table}

\begin{sloppypar}
The boundary model determines the role $\mathit{role}(\mathit{sig}, j, o)$ of each object $c'{:}o$ that argument $a_j$ points to from $o$ and from the $j$-th parameter type $T_j$ of $\mathit{sig}$, checking the roles in the order $\mathit{loc}$, $\mathit{cb}$, $\mathit{obj}$, and $\mathit{val}$.
For example, the three arguments of the \code{withContext} call in line~\ref{line:withctx} of Figure~\ref{fig:load}(b) have the roles $\mathit{loc}$, $\mathit{cb}$, and $\mathit{loc}$.
The object has the $\mathit{loc}$ role if $T_j$ is the type of \code{CoroutineContext}, of a scope, or of a continuation, because the objects of these three types hold or provide a \code{CoroutineContext}.
The object has the $\mathit{cb}$ role, which denotes a callback such as the block of \code{withContext} in Figure~\ref{fig:load}(a), if $o$ is not an opaque object and $\mathit{type}(o)$ implements a method of a callback type, which is $T_j$ or an interface that the coroutine runtime uses as a parameter type.
The object has the $\mathit{obj}$ role, which denotes an object of the coroutine runtime such as a \code{Flow} or a \code{Deferred}, if $o$ is an opaque object and $T_j$ is not \code{Object}.
An object that satisfies none of these three conditions has the $\mathit{val}$ role, which denotes a value that the coroutine runtime stores and returns, such as an element of a channel.
Appendix~\ref{app:boundary} describes the parameter types that R8 changed and the treatment of arrays, containers, and exceptions.
\end{sloppypar}

\begin{sloppypar}
Table~\ref{tab:boundary-rules} shows the rule of each role.
The $\mathit{val}$ rule stores the argument object in the exchange point $X$, and the result rule loads every object in $X$ into the call result $r$, so these two rules have the form of the field store rule and the field load rule of Table~\ref{tab:pta-rules}.
The $\mathit{obj}$ rule adds an inclusion constraint from the exchange point of the argument object to $X$, because the callee reads the values that the argument object holds.
For example, the coroutine runtime method \code{toList}, which returns the values of a \code{Flow} object as a list, receives the \code{Flow} object as an argument and reads the values that this object holds.
The $\mathit{obj}$ rule adds the opposite inclusion constraint only if $\mathit{Takes}(T_j)$ holds, that is, only if $T_j$ or a supertype of $T_j$ declares an instance method with a parameter of type \code{Object}, such as \code{emit} of \code{FlowCollector}.
Without this condition, the objects of unrelated calls that receive the same \code{Flow} object as an argument would be merged at that \code{Flow} object.
The $\mathit{cb}$ rule calls the method $m''$ with which the argument object implements a method of signature $\mathit{sig}''$ of a callback type.
The parameters of $m''$ receive the objects in $X$, a parameter of $m''$ whose declared type is a type of the coroutine runtime additionally receives the placeholder object $c{:}\mathit{ph}_l$, and the return values of $m''$ flow to $X$.
\end{sloppypar}

\begin{sloppypar}
The $\mathit{loc}$ rule is the rule that prevents the merging of C3.
For an argument object with the $\mathit{loc}$ role, the $\mathit{loc}$ rule propagates the context point of the argument object to $\mathit{CP}(c{:}\mathit{ph}_l)$, which is the context point of the placeholder object $c{:}\mathit{ph}_l$, and neither reads nor writes the exchange point of the argument object.
The $\mathit{loc}$ rule also adds to $\mathit{CP}(c{:}\mathit{ph}_l)$ an argument object that is not a placeholder object and is passed as a \code{CoroutineContext} or a scope, as $o_n$ in line~\ref{line:bd-launch} of Figure~\ref{fig:boundary}.
The context rule returns the objects in the context point of the receiver object for a call that returns a \code{CoroutineContext}, as \code{coroutineContext} in line~\ref{line:bd-ctx} of Figure~\ref{fig:boundary}.
Coroutines that are started in the same scope share the scope object, so reading or writing the exchange point of the scope object would merge the results of all these coroutines.
In Figure~\ref{fig:load}(b), the state machine object \code{c} that \code{load} passes to \code{withContext} is a continuation and therefore has the $\mathit{loc}$ role, which takes precedence over the $\mathit{cb}$ role, so the boundary model does not call \code{c.resumeWith}.
The boundary model instead returns the result of the \code{withContext} call directly through the result rule.
Calling \code{c.resumeWith} would reach \code{c.invokeSuspend}, which all suspension points of \code{load} share, and would merge the results of \code{withContext} and \code{decode} at parameter \code{\$result} (C2).
\end{sloppypar}

\begin{algorithm}[t]
\caption{Processing of a call to a coroutine runtime method}
\label{alg:boundary}
\footnotesize
\begin{algorithmic}[1]
\Require call $l$ with signature $\mathit{sig}$ analyzed in context $c$, to which the boundary model applies
\Ensure inclusion constraints for $l$
\State compute $\mathit{XPs}(c, l)$ by Eq.~(\ref{eq:exchange}) \label{ln:bd-ex}
\ForAll{$X \in \mathit{XPs}(c, l)$}
  \ForAll{argument $a_j$ of $l$ and $(c', o) \in \mathit{pt}(c{:}a_j)$} \label{ln:bd-arg}
    \State apply the rule of $\mathit{role}(\mathit{sig}, j, o)$ in Table~\ref{tab:boundary-rules} \label{ln:bd-role}
  \EndFor
  \State add $\mathit{pt}(X) \subseteq \mathit{pt}(c{:}r)$ \label{ln:bd-ret}
  \If{the return type of $\mathit{sig}$ is a type of the coroutine runtime}
    \State add the owner of $X$ to $\mathit{pt}(c{:}r)$ \label{ln:bd-owner}
  \ElsIf{the return type of $\mathit{sig}$ is a non-final framework class}
    \State add to $\mathit{pt}(c{:}r)$ a new placeholder object whose exchange point includes $\mathit{pt}(X)$ \label{ln:bd-result}
  \EndIf
  \State throw at $l$ every exception object in $\mathit{pt}(X)$ and in the failure objects in $\mathit{pt}(X)$ \label{ln:bd-throw}
\EndFor
\end{algorithmic}
\end{algorithm}

\begin{sloppypar}
Algorithm~\ref{alg:boundary} shows how the boundary model processes one call to a method of the coroutine runtime.
Line~\ref{ln:bd-ex} determines the exchange points of the call with Eq.~(\ref{eq:exchange}).
Lines~\ref{ln:bd-arg}--\ref{ln:bd-role} apply to each argument object the rule that Table~\ref{tab:boundary-rules} gives for the role of that object, and line~\ref{ln:bd-ret} applies the result rule.
If the return type of $\mathit{sig}$ is a type of the coroutine runtime, line~\ref{ln:bd-owner} additionally returns the opaque object that owns $X$, so that a later call on the returned object uses the same exchange point, as \code{d.await()} does in coroutine D of Figure~\ref{fig:load}(a).
If the return type of $\mathit{sig}$ is a non-\code{final} framework class, such as the \code{List} that \code{toList} returns, line~\ref{ln:bd-result} returns a new placeholder object whose exchange point receives the objects in $X$.
Line~\ref{ln:bd-throw} throws, at call site $l$, each exception object in $X$, which models, for example, \code{d.await()} rethrowing an exception that the block of \code{async} throws.
The pointer analysis applies Algorithm~\ref{alg:boundary} again whenever a points-to set grows, so the rules of the boundary model and the rules of Table~\ref{tab:pta-rules} are computed in a single fixed-point computation.
\end{sloppypar}

\subsection{Coroutine-Sensitive Context}
\label{sec:design:ctx}

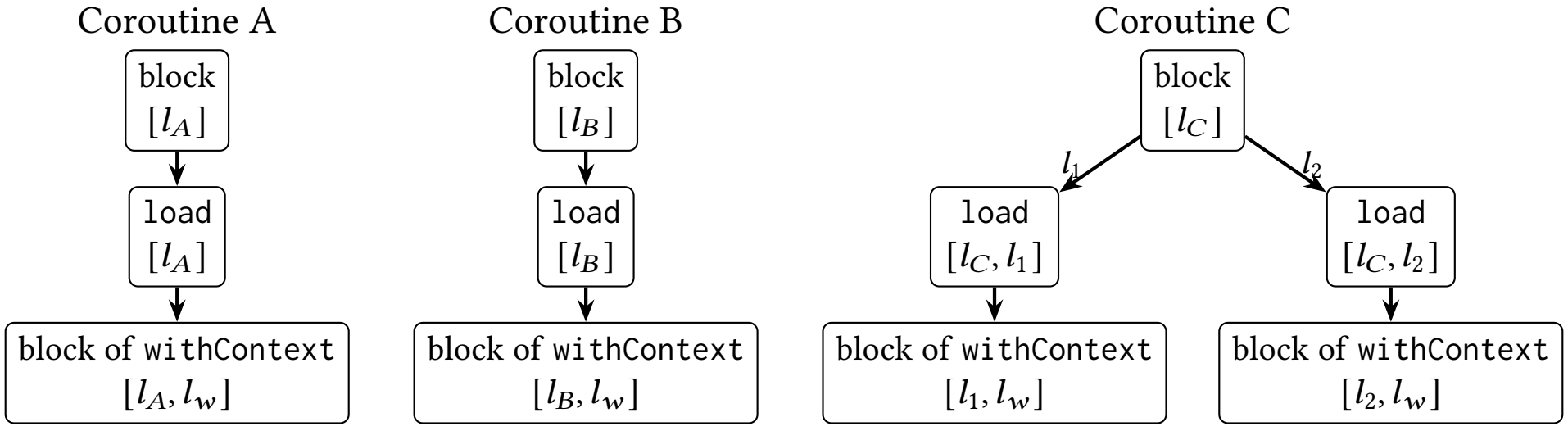
\begin{figure}[t]
\centering
\begin{tikzpicture}[
  font=\footnotesize,
  box/.style={draw, rounded corners=2pt, align=center, minimum height=0.6cm, inner sep=3pt},
  flow/.style={-{Stealth[length=1.8mm]}, thick}
]
  \node[box] (a1) at (0,0)     {block\\$[l_A]$};
  \node[box] (a2) at (0,-1.1)  {\code{load}\\$[l_A]$};
  \node[box] (a3) at (0,-2.2)  {block of \code{withContext}\\$[l_A, l_w]$};
  \draw[flow] (a1) -- (a2); \draw[flow] (a2) -- (a3);
  \node[font=\small] at (0,0.65) {Coroutine A};
  \node[box] (b1) at (3.3,0)    {block\\$[l_B]$};
  \node[box] (b2) at (3.3,-1.1) {\code{load}\\$[l_B]$};
  \node[box] (b3) at (3.3,-2.2) {block of \code{withContext}\\$[l_B, l_w]$};
  \draw[flow] (b1) -- (b2); \draw[flow] (b2) -- (b3);
  \node[font=\small] at (3.3,0.65) {Coroutine B};
  \node[box] (c1) at (8.2,0)     {block\\$[l_C]$};
  \node[box] (c2) at (6.6,-1.1)  {\code{load}\\$[l_C, l_1]$};
  \node[box] (c3) at (9.8,-1.1)  {\code{load}\\$[l_C, l_2]$};
  \node[box] (c4) at (6.6,-2.2)  {block of \code{withContext}\\$[l_1, l_w]$};
  \node[box] (c5) at (9.8,-2.2)  {block of \code{withContext}\\$[l_2, l_w]$};
  \draw[flow] (c1) -- node[left, font=\scriptsize]{$l_1$} (c2);
  \draw[flow] (c1) -- node[right, font=\scriptsize]{$l_2$} (c3);
  \draw[flow] (c2) -- (c4); \draw[flow] (c3) -- (c5);
  \node[font=\small] at (8.2,0.65) {Coroutine C};
\end{tikzpicture}
\caption{Coroutine call strings of the contexts in which each method is analyzed for coroutines A, B, and C of Figure~\ref{fig:load}(a) ($d = 2$).
  The call sites are marked in the comments of Figure~\ref{fig:load}(a),
  and the conventional context that follows the coroutine call string is omitted.}
\label{fig:coctx}
\end{figure}

\begin{sloppypar}
The coroutine-sensitive context prepends a sequence of call sites that identifies a coroutine to the context of Section~\ref{sec:bg:pta}.
The block of a coroutine is a callback of the coroutine runtime call that started the coroutine, and the suspend functions that the block calls belong to the same coroutine.
This paper calls the sequence of call sites that a context keeps in order to distinguish coroutines the coroutine call string.
Eq.~(\ref{eq:coctx}) divides a context $c$ into the coroutine call string $\mathit{co}(c)$, which holds at most $d$ call sites, and the conventional context $\mathit{base}(c)$.
\begin{equation}
  c = \mathit{co}(c) \cdot \mathit{base}(c), \qquad |\mathit{co}(c)| \leq d
  \label{eq:coctx}
\end{equation}
\end{sloppypar}

\begin{sloppypar}
Figure~\ref{fig:coctx} shows the coroutine call strings for the three coroutines of Figure~\ref{fig:load}(a), where $l_A$, $l_B$, and $l_C$ are the call sites of \code{launch}, $l_w$ is the call site of \code{withContext} in \code{load}, and $l_1$ and $l_2$ are the two call sites of \code{load} in coroutine C.
The block of coroutine A is called back by the \code{launch} call at $l_A$ and is analyzed with the coroutine call string $[l_A]$, and \code{load} inherits $[l_A]$ from the block.
Likewise, \code{load} of coroutine B is analyzed with $[l_B]$, so a single analysis of \code{load} no longer receives the arguments of both coroutines (C1).
The call of the \code{withContext} block at $l_w$ appends $l_w$ to the coroutine call string.
In coroutine C, the two calls of \code{load} append $l_1$ and $l_2$, respectively.
\end{sloppypar}

\begin{sloppypar}
Eq.~(\ref{eq:coselect}) defines the context in which callee $m'$ is analyzed when call site $l$ of method $m$, analyzed in context $c$, invokes $m'$ on receiver object $c'{:}o$.
\begin{equation}
  \begin{gathered}
  \mathit{Select}_{\mathit{co}}(c, l, c'{:}o, m') =
    \mathit{CallStr}(c, l, c'{:}o, m') \cdot \mathit{Select}(\mathit{base}(c), l, c'{:}o, m') \\[4pt]
  \mathit{CallStr}(c, l, c'{:}o, m') =
  \begin{cases}
    \mathit{last}_d(\mathit{co}(c) \cdot l) & \text{if $m'$ is a suspend callback of call $l$} \\
    \mathit{last}_d(\mathit{co}(c) \cdot l) & \text{if } \mathit{Susp}(m') \text{ and } \mathit{Multi}(m, l) \\
    \mathit{co}(c) & \text{if } \mathit{Susp}(m') \\
    \mathit{co}(c') & \text{if the call has a receiver object} \\
    \epsilon & \text{otherwise}
  \end{cases}
  \end{gathered}
  \label{eq:coselect}
\end{equation}
where $\mathit{Select}$ is the context selector of Section~\ref{sec:bg:pta}, $\epsilon$ is the empty sequence, and the first case whose condition holds determines $\mathit{CallStr}$.
$\mathit{Susp}(m')$ holds if the last parameter type of $m'$ is the continuation type, in which case $m'$ is a suspend function, or if the class that declares $m'$ extends a class in $\mathbb{K}_{\mathit{core}}$, in which case $m'$ is a method of a state machine such as \code{invokeSuspend}.
A suspend callback of call $l$ is a method that satisfies $\mathit{Susp}$ and that the $\mathit{cb}$ rule of the boundary model calls at $l$.
$\mathit{Multi}(m, l)$ holds if $m$ contains two or more call sites that call the same method as $l$.
\end{sloppypar}

\begin{sloppypar}
The five cases of Eq.~(\ref{eq:coselect}) have the following reasons.
In the first case, a call from the coroutine runtime to a suspend callback starts a coroutine, so the call site $l$ is appended.
In the second and third cases, a call to a suspend method stays inside the coroutine of the caller, so both cases start from $\mathit{co}(c)$.
The second case appends $l$, because the caller calls the same suspend method at several call sites, as coroutine C of Figure~\ref{fig:coctx} does at $l_1$ and $l_2$.
The third case appends nothing, because a single call site distinguishes nothing beyond the context of the caller.
We count call sites by method references with the same class, name, and parameter types, and we never append the call site of a constructor call.
In the fourth case, a call of any other method on an object takes the coroutine call string from the heap context of the receiver object, because an object that is allocated inside a coroutine belongs to that coroutine.
In the fifth case, the remaining calls, which are static calls of methods that are not suspend methods, have the empty coroutine call string, so that code shared by all coroutines is not analyzed again for each coroutine.
\end{sloppypar}

\begin{sloppypar}
Eq.~(\ref{eq:coheap}) defines the heap context of the objects that allocation site $i$ creates.
\begin{equation}
  \mathit{Select}_{H,\mathit{co}}(c, i) =
  \begin{cases}
    \mathit{co}(c) \cdot \mathit{Select}_H(\mathit{base}(c), i) & \text{if } \mathit{type}(o_i)\text{ extends a class in } \mathbb{K}_{\mathit{base}} \\
    \mathit{co}^-(c) \cdot \mathit{Select}_H(\mathit{base}(c), i) & \text{otherwise}
  \end{cases}
  \label{eq:coheap}
\end{equation}
where $\mathit{co}^-(c)$ is $\mathit{co}(c)$ without the call sites that the second case of Eq.~(\ref{eq:coselect}) appended.
An allocated object thus inherits the coroutine call string of the allocating method, but only state machine objects inherit the call sites of suspend method calls.
A state machine object holds spill fields and must therefore be separated per call site.
If other objects kept these call sites, every call on such an object would inherit the call sites through the fourth case, and the code that processes the object would be analyzed once per call site.
\end{sloppypar}

\section{Evaluation}
\label{sec:eval}

\begin{sloppypar}
This section evaluates the proposed analysis on a benchmark with ground truth and on 20 real-world apps, and answers the following five research questions.
\end{sloppypar}
\begin{itemize}
  \item \textbf{RQ1.} Does the proposed analysis find taint flows through coroutines more precisely than the conventional analysis?
  \item \textbf{RQ2.} Does the proposed analysis complete on real-world apps optimized by R8, and at what cost?
  \item \textbf{RQ3.} How much does each component of the proposed analysis contribute to the results?
  \item \textbf{RQ4.} How accurate is the coroutine runtime identification?
  \item \textbf{RQ5.} Does lengthening the context of the conventional analysis achieve the same effect as the proposed analysis?
\end{itemize}

\subsection{Experimental Setup}
\label{sec:eval:setup}

\begin{sloppypar}
We implemented the proposed analysis in a Java pointer analyzer that we wrote following the design of Tai-e~\cite{tan2023taie}.
The analyzer converts the Dalvik bytecode of an APK into Java bytecode with dex2jar~\cite{dex2jar}.
We set $\theta_{\mathit{cov}} = 0.8$, $\theta_{\mathit{size}} = 8$, $\theta_{\mathit{score}} = 1.9$, and $\theta_{\mathit{pkg}} = 0.25$.
The name of an analysis variant consists of the baseline context sensitivity and the letters of the enabled components.
\textsf{1obj}, \textsf{2obj}, and \textsf{2call} denote 1-object sensitivity, 2-object sensitivity, and 2-call-site sensitivity, each with a heap context length of 1.
\textsf{T} denotes tag splitting, \textsf{S} denotes per-state field splitting, \textsf{B} denotes the boundary model, and \textsf{C} denotes the coroutine-sensitive context with $d = 1$.
The coroutine-sensitive context starts from the callbacks that the boundary model calls and does not work without the boundary model, so the variant without \textsf{B} is \vBT{}.
Appendix~\ref{app:eval} lists all variants (Table~\ref{tab:variants}) and their shared settings.
\end{sloppypar}

\begin{sloppypar}
No public benchmark has ground truth for taint flows through coroutines, so we built the benchmark CoroBench.
CoroBench consists of 158 cases in 14 Android apps, and each app groups the cases whose taint flows pass through the same feature of coroutines (Appendix~\ref{app:eval}).
Each case has positive sinks, which receive a tainted value at run time, and the same number of negative sinks, which receive only untainted values, and CoroBench has 169 positive sinks and 169 negative sinks in total.
A reported flow to a positive sink is a true positive (TP), a positive sink without a reported flow is a false negative (FN), and a reported flow to a negative sink is a false positive (FP).
We built each app as a release build with the default settings of R8 and report the results of the release builds.
To check that the proposed analysis does not change the results of apps that do not use coroutines, we also analyzed the 39 apps of TaintBench~\cite{luo2022taintbench} and the 25 apps of ICC-Bench~\cite{wei2014amandroid}.
\end{sloppypar}

\begin{sloppypar}
The real-world apps are 20 APKs that F-Droid~\cite{fdroid} distributes.
We sorted the 29 apps that include the coroutine runtime and were built with R8 by the size of their dex files, selected 17 apps at regular intervals, and added 3 apps that we had used during development, before inspecting any analysis result.
For 5 of the 20 apps, we built the app from source to obtain the mapping file of R8 and confirmed that the dex files of the built APK are identical to the dex files of the distributed APK.
We analyzed the real-world apps with OpenJDK 25 on an Ubuntu 24.04 machine with an Intel Core i9-11900 CPU and 31\,GB of memory, with a heap limit of 24\,GB and a time limit of 3,600 seconds.
Each reported analysis time is the median of 3 runs, and the number of reported flows was identical across the 3 runs for every app and every variant.
\end{sloppypar}

\subsection{Precision and Recall (RQ1)}
\label{sec:eval:precision}

\begin{table}[t]
\centering
\caption{Per-app results on the release builds of CoroBench.}
\label{tab:rq1}
\footnotesize
\begin{tabular*}{\linewidth}{@{\extracolsep{\fill}}lrrrrrrrrrr@{}}
\toprule
 & & \multicolumn{3}{c}{\vB} & \multicolumn{3}{c}{\vBT} & \multicolumn{3}{c}{\vF} \\
\cmidrule(lr){3-5}\cmidrule(lr){6-8}\cmidrule(l){9-11}
App & Positive sinks & TP & FP & FN & TP & FP & FN & TP & FP & FN \\
\midrule
\app{Builders} & 12 & 11 & 10 & 1 & 11 & 6 & 1 & 12 & 1 & 0 \\
\app{ContextSwitch} & 12 & 12 & 12 & 0 & 12 & 11 & 0 & 12 & 0 & 0 \\
\app{StateMachine} & 20 & 20 & 11 & 0 & 20 & 10 & 0 & 20 & 4 & 0 \\
\app{Bridges} & 10 & 9 & 9 & 1 & 10 & 8 & 0 & 10 & 3 & 0 \\
\app{Channels} & 12 & 0 & 0 & 12 & 0 & 0 & 12 & 12 & 1 & 0 \\
\app{Flows} & 19 & 19 & 18 & 0 & 17 & 15 & 2 & 19 & 5 & 0 \\
\app{HotFlows} & 9 & 5 & 4 & 4 & 5 & 4 & 4 & 9 & 0 & 0 \\
\app{JobsAndContexts} & 10 & 8 & 8 & 2 & 8 & 7 & 2 & 9 & 3 & 1 \\
\app{AndroidScopes} & 11 & 11 & 11 & 0 & 9 & 8 & 2 & 11 & 8 & 0 \\
\app{SharedHelpers} & 11 & 10 & 10 & 1 & 10 & 10 & 1 & 11 & 6 & 0 \\
\app{JavaInterop} & 7 & 5 & 5 & 2 & 5 & 3 & 2 & 5 & 1 & 2 \\
\app{R8Merging} & 12 & 12 & 12 & 0 & 12 & 8 & 0 & 12 & 0 & 0 \\
\app{Cancellation} & 14 & 11 & 11 & 3 & 11 & 10 & 3 & 12 & 9 & 2 \\
\app{LowLevel} & 10 & 10 & 10 & 0 & 10 & 6 & 0 & 10 & 9 & 0 \\
\midrule
Total & 169 & 143 & 131 & 26 & 140 & 106 & 29 & 164 & 50 & 5 \\
Precision & & \multicolumn{3}{c}{0.522} & \multicolumn{3}{c}{0.569} & \multicolumn{3}{c}{0.766} \\
Recall & & \multicolumn{3}{c}{0.846} & \multicolumn{3}{c}{0.828} & \multicolumn{3}{c}{0.970} \\
F1 & & \multicolumn{3}{c}{0.646} & \multicolumn{3}{c}{0.675} & \multicolumn{3}{c}{0.856} \\
\bottomrule
\end{tabular*}
\end{table}

\begin{sloppypar}
Table~\ref{tab:rq1} shows the results of three variants on CoroBench.
Compared with \vB{}, \vF{} reduces the false positives from 131 to 50 and the false negatives from 26 to 5, which raises the precision from 0.522 to 0.766 and the recall from 0.846 to 0.970.
\vB{} reports a flow to 131 of the 169 negative sinks, and \vBT{} reduces the false positives only to 106.
\end{sloppypar}

\begin{sloppypar}
\vF{} also improves the recall, most visibly in \app{Channels}, in which \vB{} and \vBT{} find none of the 12 positive sinks and \vF{} finds all 12.
The implementation of channels stores elements in an \code{AtomicReferenceArray}, a platform class whose method bodies are absent from the class files of the Android platform, and our analyzer has no model of this class.
The variants that analyze the bodies of the coroutine runtime therefore cannot connect the stores and the reads of channel elements, whereas the boundary model passes the elements through exchange points.
An analyzer that models the atomic reference classes may consequently show a smaller difference in recall.
\end{sloppypar}

\begin{sloppypar}
Of the 50 false positives of \vF{}, 38 are also false positives of \vB{} and \vBT{}.
The main cause of these shared false positives is that our analyzer, following the default policy of Tai-e, represents the exception objects of one type with a single abstract object, so an exception with a tainted message and an exception with a clean message are not distinguished, and all evaluated variants report the same 28 negative sinks.
Another 11 false positives of \vF{} are absent in \vBT{} and arise mostly from the approximations of the boundary model that Section~\ref{sec:discussion} discusses.
Of the 5 false negatives of \vF{}, 2 arise because our analyzer has no models of \code{ThreadLocal} and \code{CompletableFuture}, 2 arise from the boundary model, and 1 arises from an omission of the coroutine runtime identification.
On the 64 apps that do not use coroutines, \vBT{} and \vF{} report identical sets of flows.
\end{sloppypar}

\begin{sloppypar}
The real-world apps have no ground truth, so we judged the flows that \vBT{} and \vF{} report differently by reading the paths that the analyzer outputs (Appendix~\ref{app:eval}).
The two variants report the same source--sink pairs on 15 of the 20 apps.
None of the 56 flows that only \vBT{} reports was judged feasible.
Of the 55 flows that only \vF{} reports, 12 were judged feasible, and 11 of these 12 flows pass a result object through a \code{StateFlow}, which \vBT{} loses at the unmodeled atomic reference class.
Another 34 of the 55 flows were judged false positives, and 24 of these 34 flows have a single cause in the underlying analyzer, which does not filter objects by type at casts to array types.
\end{sloppypar}

\subsection{Scalability on Real-World Apps (RQ2)}
\label{sec:eval:scale}

\begin{table}[t]
\centering
\caption{Sizes and analysis results of the real-world apps. ``dex'' is the size of the dex files (MB),
  ``merged'' is the number of lambda classes merged by R8, and times are in seconds. ``--'' means that the analysis did not complete because it ran out of memory.}
\label{tab:apps}
\footnotesize
\setlength{\tabcolsep}{3pt}
\begin{tabular*}{\linewidth}{@{\extracolsep{\fill}}lrrrrrrrrr@{}}
\toprule
 & & & & \multicolumn{3}{c}{Analysis time} & \multicolumn{3}{c}{Number of flows} \\
\cmidrule(lr){5-7}\cmidrule(l){8-10}
App & dex & Classes & Merged & \vB & \vBT & \vF & \vB & \vBT & \vF \\
\midrule
duckassist & 0.5 & 621 & 47 & 3 & 5 & 5 & 13 & 8 & 8 \\
discreetlauncher & 1.2 & 1,223 & 85 & 6 & 7 & 9 & 0 & 0 & 0 \\
floating\_mute & 1.5 & 1,638 & 126 & 10 & 10 & 11 & 20 & 21 & 21 \\
subread & 1.7 & 2,055 & 205 & 50 & 25 & 32 & 13 & 10 & 27 \\
splitz & 2.4 & 2,868 & 336 & 311 & 79 & 100 & 18 & 6 & 6 \\
golwallpaper & 2.5 & 2,988 & 371 & 747 & 59 & 76 & 29 & 9 & 9 \\
sopadeletras & 2.7 & 3,159 & 416 & -- & 146 & 160 & -- & 16 & 16 \\
trails & 3.1 & 3,930 & 435 & 688 & 173 & 89 & 14 & 5 & 5 \\
athena & 3.4 & 3,892 & 344 & 244 & 92 & 96 & 46 & 10 & 12 \\
parceltracker & 3.9 & 4,548 & 477 & 155 & 167 & 171 & 23 & 13 & 13 \\
wallos & 4.5 & 5,366 & 653 & -- & 953 & 1,682 & -- & 21 & 21 \\
tvremote & 4.5 & 4,465 & 246 & 180 & 192 & 202 & 11 & 11 & 11 \\
tabgreater & 4.7 & 5,386 & 720 & -- & 412 & 2,225 & -- & 83 & 90 \\
barcodescanner & 5.1 & 4,959 & 525 & 64 & 34 & 53 & 671 & 135 & 135 \\
smartautoclicker & 5.6 & 6,500 & 1,002 & -- & 689 & 613 & -- & 33 & 33 \\
scenepeek & 7.0 & 8,091 & 1,149 & -- & 92 & 111 & -- & 5 & 5 \\
Material Files & 7.3 & 7,907 & 542 & 51 & 42 & 46 & 530 & 56 & 56 \\
Tusky & 7.7 & 8,094 & 1,129 & -- & 622 & 375 & -- & 183 & 138 \\
libretube & 8.6 & 6,900 & 797 & 1,617 & 69 & 65 & 291 & 85 & 101 \\
p2play & 10.5 & 15,019 & 1 & 18 & 22 & 29 & 16 & 16 & 16 \\
\bottomrule
\end{tabular*}
\end{table}

\begin{sloppypar}
Table~\ref{tab:apps} shows the analysis times and the numbers of reported flows on the 20 real-world apps.
\vB{} exhausts the 24\,GB heap on 6 of the 20 apps, whereas \vBT{} and \vF{} complete on all 20 apps, and no run exceeded the time limit.
The 6 apps on which \vB{} does not complete are not the largest apps, and \vB{} completes in 18 seconds on the largest app, p2play, in which R8 merged only one lambda class.
The pre-analysis code transformation is what makes the analysis complete, because \vB{} and \vBT{} differ only in tag splitting and per-state field splitting.
On the 14 apps on which \vB{} completes, the pre-analysis code transformation also reduces the total analysis time from 4,144 seconds to 976 seconds and the number of reported flows from 1,695 to 385.
\end{sloppypar}

\begin{sloppypar}
The boundary model and the coroutine-sensitive context add a small cost.
The ratio of the analysis time of \vF{} to the analysis time of \vBT{} has a median of 1.10 and is at most 1.3 on 16 of the 20 apps, and \vF{} is faster than \vBT{} on 4 apps.
The ratio exceeds 1.5 on wallos, tabgreater, and barcodescanner, and reaches 5.40 on tabgreater.
In these three apps, R8 moved all classes into a single package, so the package-based step of the coroutine runtime identification is not applicable and a part of the coroutine runtime is not identified.
The unidentified methods of the coroutine runtime are analyzed as app code, once for each coroutine-sensitive context.
The median ratio is 1.27 on the 10 apps in which R8 moved all classes into a single package and 1.03 on the other 10 apps.
\end{sloppypar}

\subsection{Contribution of the Components (RQ3)}
\label{sec:eval:ablation}

\begin{table}[t]
\centering
\caption{Results of the variants with longer contexts (upper part) and of the ablation variants (lower part).
  The left side shows the results on CoroBench, and the right side shows the analysis times in seconds on 5 real-world apps.
  ``--'' means that the analysis ran out of memory.}
\label{tab:ablation}
\footnotesize
\setlength{\tabcolsep}{4pt}
\begin{tabular*}{\linewidth}{@{\extracolsep{\fill}}lrrrrrrrr@{}}
\toprule
 & \multicolumn{3}{c}{CoroBench} & \multicolumn{5}{c}{Analysis time on real-world apps} \\
\cmidrule(lr){2-4}\cmidrule(l){5-9}
Variant & TP & FP & FN & discreetlauncher & sopadeletras & parceltracker & Tusky & p2play \\
\midrule
\vB & 143 & 131 & 26 & 6 & -- & 155 & -- & 18 \\
\vBB & 142 & 130 & 27 & 9 & -- & -- & -- & 21 \\
\vBC & 143 & 131 & 26 & 8 & -- & -- & -- & 21 \\
\vBT & 140 & 106 & 29 & 7 & 146 & 167 & 622 & 22 \\
\vBTT & 138 & 103 & 31 & 9 & -- & -- & -- & 25 \\
\midrule
\vF & 164 & 50 & 5 & 9 & 160 & 171 & 375 & 29 \\
\vFt & 159 & 133 & 10 & 8 & -- & 454 & -- & 26 \\
\vFs & 164 & 63 & 5 & 9 & -- & 282 & 642 & 28 \\
\vFc & 164 & 58 & 5 & 8 & 147 & 149 & 379 & 30 \\
\vFd & 164 & 44 & 5 & 9 & 326 & 531 & 839 & 29 \\
\bottomrule
\end{tabular*}
\end{table}

\begin{sloppypar}
The lower part of Table~\ref{tab:ablation} shows the variants that remove one component from \vF{}, measured on CoroBench and on the 5 real-world apps for which we obtained mapping files.
Tag splitting contributes the most.
Without tag splitting (\vFt{}), the false positives on CoroBench increase from 50 to 133, and the analysis does not complete on 2 of the 5 apps.
Without the boundary model (\vBT{}), the false positives increase by 56 and the true positives decrease by 24.
Without per-state field splitting (\vFs{}), the false positives increase by 13, and the analysis of sopadeletras does not complete.
The contribution of the coroutine-sensitive context is smaller.
Without the coroutine-sensitive context (\vFc{}), the false positives increase by 8, and 7 of these 8 false positives are in \app{StateMachine} and \app{SharedHelpers}, in which several coroutines call the same suspend function.
The length $d$ of the coroutine call string trades precision for cost.
Increasing $d$ from 1 to 2 (\vFd{}) reduces the false positives from 50 to 44, but multiplies the analysis time by 2.0 on sopadeletras, by 2.2 on Tusky, and by 3.1 on parceltracker, which is why we use $d = 1$ as the default.
The variant \vFh{}, which attaches the coroutine call string only to method contexts and to the heap contexts of state machine objects, has 51 false positives and reports the same flows as \vF{} on the 5 apps.
\end{sloppypar}

\subsection{Accuracy of the Coroutine Runtime Identification (RQ4)}
\label{sec:eval:ident}

\begin{sloppypar}
We compare the classes and methods that the coroutine runtime identification finds with the mapping files of R8, and Table~\ref{tab:ident} in Appendix~\ref{app:eval} shows the result for each app.
The ground-truth classes are the classes whose original names start with \code{kotlinx.coroutines}, and the ground-truth methods are the methods whose original enclosing class is a ground-truth class.
We collected the shapes of library classes from six versions of the coroutine runtime, from 1.6.4 to 1.10.2, and excluded the CoroBench app \app{LowLevel}, which does not use the coroutine runtime.
Over the 5 real-world apps with mapping files, the class-level precision is 0.994 and the class-level recall is 0.887, and the method-level precision and recall are 0.944 and 0.935.
The class-level precision is at least 0.98 on every app, so the identification rarely classifies app code as the coroutine runtime.
The class-level recall is at least 0.94 on the four real-world apps that keep the package structure, but is 0.479 on sopadeletras, in which R8 moved all classes into a single package, so that only the classes that satisfy $\mathit{Rt}_{\mathit{cls}}$ and the classes that the reference-based extension reaches from them are identified.
The method-level precision is lower than the class-level precision, because the body of an app lambda that R8 merged into a coroutine runtime class is classified together with that class.
\end{sloppypar}

\begin{sloppypar}
The errors of the identification have a small effect on the analysis results.
The variant \vFm{}, which uses the ground-truth classes instead of the identified classes, has 165 true positives, 54 false positives, and 4 false negatives on CoroBench, and differs from \vF{} on 5 sinks.
On the 5 real-world apps, \vFm{} and \vF{} report the same source--sink pairs except for 5 pairs of Tusky.
The main effect of unidentified coroutine runtime code is the analysis cost reported in Section~\ref{sec:eval:scale}.
\end{sloppypar}

\subsection{Comparison with Longer Contexts (RQ5)}
\label{sec:eval:context}

\begin{sloppypar}
The upper part of Table~\ref{tab:ablation} shows the conventional analysis with a context length of 2.
Increasing the context length from 1 to 2 changes the verdicts on only a few of the 338 sinks, namely 2 sinks for \vBB{}, no sink for \vBC{}, and 5 sinks for \vBTT{}.
The false positives of these three variants are 130, 131, and 103, respectively, whereas \vF{} has 50 false positives.
Longer contexts thus do not reduce the false positives, which supports the explanation of C3 that the objects of different coroutines are merged at shared objects of the coroutine runtime, which no context splits.
Longer contexts are also costly.
The three variants with a context length of 2 run out of memory on 3 of the 5 real-world apps, including parceltracker, which \vB{}, \vBT{}, and \vF{} analyze in 155, 167, and 171 seconds, respectively.
\end{sloppypar}

\section{Discussion}
\label{sec:discussion}

\begin{sloppypar}
This section discusses the limitations of the proposed analysis according to the component that causes each limitation, and the threats to the validity of the evaluation.
\end{sloppypar}

\paragraph{Boundary model.}
\begin{sloppypar}
The boundary model approximates the behavior of the coroutine runtime with the rules of Table~\ref{tab:boundary-rules}, and three approximations produce false positives.
First, an exchange point does not distinguish the order and the positions in which objects are stored, so the elements of two flows that an operator pairs, and the elements that are sent in turn to one channel, are not distinguished.
Second, an object held in a static field of a coroutine runtime class is represented by one placeholder object per static field, and the objects of unrelated calls that receive this placeholder object as an argument are merged at the exchange point of the placeholder object.
Third, by Eq.~(\ref{eq:exchange}), a virtual call stores its arguments in the exchange points of all opaque objects that the receiver variable points to, including objects on which the call is not made at run time.
These three approximations cause 6 of the 11 false positives that are absent in \vBT{} and arise in \vF{}.
The boundary model is also not sound.
Because the boundary model determines the role of an argument from the declared type of the parameter, the boundary model misses a flow when the coroutine runtime treats an argument differently from the rule of that role.
For example, the boundary model passes the cause exception given to \code{cancel} to completion handlers, but does not throw this exception at the suspension points of the cancelled coroutine.
In addition, the rules are applied only to calls of the methods in $\mathbb{M}_{\mathit{op}}$, so the code of the coroutine runtime that R8 inlined into app methods is analyzed as app code.
\end{sloppypar}

\paragraph{Coroutine runtime identification.}
\begin{sloppypar}
The accuracy of the identification depends on the information that R8 leaves in the APK.
In the 10 real-world apps in which R8 moved all classes into a single package, the package-based step is not applicable, and the unidentified code of the coroutine runtime rarely changed the reported flows but increased the analysis cost.
On 3 real-world apps, the peak heap usage of \vF{} is at least 23.3\,GB, so analyzing a larger app of this kind may not complete within the 24\,GB limit.
The identification also depends on the library versions from which we collected shapes, and 5 of the 20 real-world apps include version 1.11.0 of the coroutine runtime, which is newer than the collected versions.
Finally, the body of an app lambda that R8 merged into a coroutine runtime class is classified as a method of the coroutine runtime and is not analyzed, so the flows through this body are missed.
\end{sloppypar}

\paragraph{Threats to validity.}
\begin{sloppypar}
We built CoroBench together with the analyzer, so the cases of CoroBench may be biased toward the code forms that the proposed analysis handles, and we mitigate this threat with the 20 real-world apps that we selected before inspecting any result.
All conventional variants are implemented in our analyzer, and we did not compare with public tools such as FlowDroid~\cite{arzt2014flowdroid}.
We made the manual verdicts on the real-world apps without running the apps, and 45 of the 90 flows that were judged false positives are presumed false positives for which no infeasible step was confirmed.
On the real-world apps, we measured \vB{} and \vBT{} with an earlier version of the analyzer than \vF{}.
The changes between the two versions are confined to the code of the identification and of the boundary model, and re-measuring \vB{} and \vBT{} on CoroBench with the later version produced the same verdicts.
Finally, the evaluated apps are open-source apps built with R8 whose dex files are at most 10.5\,MB, and we did not evaluate larger commercial apps or APKs transformed by other obfuscators, for which $\mathit{Str}$ is unusable if the obfuscator encrypts string constants.
\end{sloppypar}

\section{Related Work}
\label{sec:related_work}

\paragraph{Static taint analysis of Android apps.}
\begin{sloppypar}
Static taint analyses of Android apps model how the framework calls the app, namely the lifecycle and the callbacks of components~\cite{arzt2014flowdroid,gordon2015droidsafe,huang2015droidinfer}, inter-component communication~\cite{li2015iccta,wei2014amandroid,samhi2021raicc}, the implicit control flow through framework callbacks~\cite{cao2015edgeminer,yang2015callbacks}, and summaries of framework methods~\cite{arzt2016stubdroid}.
These analyses model the framework that the device provides, whereas the coroutine runtime is packaged in the APK and is analyzed as ordinary library code.
Empirical studies report that taint analysis tools miss flows contrary to their documented capabilities~\cite{pauck2018reprodroid}, behave unexpectedly under some configurations~\cite{mordahl2021config}, and build call graphs that miss executed methods~\cite{samhi2024callgraph,helm2024totalrecall}.
CleanDroid~\cite{arzt2021cleandroid} and FPC~\cite{he2023fpc} reduce the memory usage of IFDS-based taint analysis without changing the precision of the taint analysis.
Krishnamurthy et al.~\cite{krishnamurthy2022kotlin} identify 18 problems that arise when existing Java taint analysis tools analyze Kotlin programs, but exclude coroutines from the scope of their study.
To the best of our knowledge, the proposed analysis is the first static analysis that handles the taint flows of Kotlin coroutines in release APKs transformed by R8.
\end{sloppypar}

\paragraph{Static analysis of asynchronous programs.}
\begin{sloppypar}
Static analysis of asynchronous behavior has been studied mainly for JavaScript, for the event loop of Node.js~\cite{madsen2015nodejs} and for promises~\cite{madsen2017promises,alimadadi2018promisekeeper}.
In these studies, the language specification or the execution platform defines the asynchronous semantics, so an analysis can model that semantics directly.
In contrast, Kotlin coroutines are implemented by compiler-generated state machines and by a library, so the proposed analysis must recover the state machines and the coroutine runtime from code transformed by R8.
\end{sloppypar}

\paragraph{Library modeling and library detection.}
\begin{sloppypar}
The boundary model is closest to work that approximates the effect of a library without analyzing the bodies of the library~\cite{ali2012apponly,ali2013averroes,arzt2016stubdroid,chen2022jasmine}.
An over-approximation such as Averroes treats all objects that pass through the library together, so applying such an over-approximation to the coroutine runtime merges the objects of all coroutines as in C3.
The boundary model instead keeps a separate exchange point for each opaque object and, for static calls, for each pair of a call site and a calling context.
Detectors of third-party libraries in obfuscated Android apps~\cite{backes2016libscout,li2017libd,zhang2019libid,zhan2021atvhunter,wu2023libscan,xie2024libhunter} also use the type information that survives renaming, and Xie et al.~\cite{xie2024libhunter} show that the optimizations of R8 degrade these detectors.
These detectors decide which libraries and versions an app contains, whereas the proposed analysis must decide the individual classes and methods whose bodies the pointer analysis skips.
\end{sloppypar}

\paragraph{Context sensitivity.}
\begin{sloppypar}
Many kinds of context sensitivity improve the precision and the cost of pointer analysis~\cite{sharir1981,shivers1991,milanova2005,smaragdakis2011,kastrinis2013hybrid,thiessen2017ctx,he2022qilin,ma2023cutshortcut}, and selective approaches choose the methods that receive contexts or the context depth of each method~\cite{smaragdakis2014introspective,jeong2017datadriven,li2018zipper,tan2021unity}.
The work closest to the coroutine-sensitive context is context tunneling~\cite{jeon2018tunneling}, which keeps important context elements by passing the context of the caller unchanged at unimportant calls, and with which call-site sensitivity can become more precise than object sensitivity~\cite{jeon2022returncfa}.
The coroutine-sensitive context likewise passes the coroutine call string of the caller unchanged at calls of suspend methods.
However, context tunneling learns the calls at which the context is passed unchanged, whereas the coroutine-sensitive context selects these calls according to the semantics of coroutines.
Because the coroutine-sensitive context keeps the coroutine call string in front of the conventional context, the techniques above remain applicable to the conventional context.
\end{sloppypar}

\section{Conclusion}
\label{sec:conclusion}

\begin{sloppypar}
This paper proposed a context-sensitive pointer analysis for finding taint flows through Kotlin coroutines in release APKs transformed by R8.
On CoroBench, the proposed analysis reduces the false positives of the 1-object-sensitive analysis from 131 to 50 and the false negatives from 26 to 5, and on 20 real-world apps the proposed analysis completes on all apps, whereas the 1-object-sensitive analysis runs out of memory on 6 apps.
In future work, we plan to improve the recall of the coroutine runtime identification on apps in which R8 moved all classes into a single package and to refine exchange points so that an exchange point distinguishes the order and the positions of the stored objects.
\end{sloppypar}

\section*{Data-Availability Statement}

\begin{sloppypar}
The artifact of this paper consists of the source code of the analyzer, CoroBench with the ground truth of every sink, the APKs and the R8 mapping files of the real-world apps, and the experimental results.
We will make the source code available in a public GitHub repository and archive the artifact on Zenodo.
\end{sloppypar}

\begin{acks}
This work was supported by the Institute of Information \& Communications Technology Planning \& Evaluation(IITP) grant funded by the Korea government(MSIT) (RS-2026-25585348, Graduate School of Security Convergence(AI)(Gachon University)).
\end{acks}

\bibliography{references}

\clearpage
\appendix

\section{Rules of P/Taint and Context Selectors}
\label{app:taint}

\begin{sloppypar}
Table~\ref{tab:selectors} summarizes the context selectors of the two kinds of context sensitivity described in Section~\ref{sec:bg:pta}, and Table~\ref{tab:taint-rules} shows the rules of P/Taint.
\end{sloppypar}

\begin{table}[t]
\centering
\caption{Context selectors of two kinds of context sensitivity.
  In both, the heap context is $\mathit{Select}_H(c, i) = \mathit{last}_{h}(c)$.}
\label{tab:selectors}
\footnotesize
\begin{tabular*}{\linewidth}{@{\extracolsep{\fill}}llll@{}}
\toprule
Sensitivity & Context element &
  Virtual call: $\mathit{Select}(c, l, c'{:}o, m')$ &
  Static call: $\mathit{Select}(c, l, \bot, m')$ \\
\midrule
Call-site & Call site &
  $\mathit{last}_k(c \cdot l)$ & $\mathit{last}_k(c \cdot l)$ \\
Object & Receiver allocation site &
  $\mathit{last}_k(c' \cdot o)$ & $c$ \\
\bottomrule
\end{tabular*}
\end{table}

\begin{table}[t]
\centering
\caption{Taint analysis rules of P/Taint.
  Each call statement is in a method analyzed in context $c$,
  and $m'$ is the callee determined by the call rules of Table~\ref{tab:pta-rules}.}
\label{tab:taint-rules}
\footnotesize
\begin{tabular*}{\linewidth}{@{\extracolsep{\fill}}lll@{}}
\toprule
Rule & Condition & Result \\
\midrule
Source & $m' \in \mathit{Src}$ &
  $(\epsilon, t_l^{T}) \in \mathit{pt}(c{:}r)$,
  where $T$ is the return type of $m'$ \\
Transfer & $(m', u, w) \in \mathit{Trans}$ &
  $\forall (\_, t_{l'}^{T}) \in \mathit{pt}(c{:}\mathit{var}(l, u)):\;
   (\epsilon, t_{l'}^{T_w}) \in \mathit{pt}(c{:}\mathit{var}(l, w))$, \\
 & & where $T_w$ is the declared type of $\mathit{var}(l, w)$ \\
Sanitizer & $(m', j) \in \mathit{San}$ &
  exclude taint objects from
  $\mathit{pt}(c{:}a_j) \subseteq \mathit{pt}(c_t{:}p_j^{m'})$ \\
Sink & $(m', j) \in \mathit{Sink}$ &
  report flow $(l', l)$ if
  $\exists (\_, t_{l'}^{T}) \in \mathit{pt}(c{:}a_j)$ \\
\bottomrule
\end{tabular*}
\end{table}

\begin{sloppypar}
Table~\ref{tab:taint-rules} presents the rules of P/Taint in the notation of Table~\ref{tab:pta-rules}.
Each rule applies to a call statement $r = x.\mathit{sig}(a_1, \ldots, a_n)$ or $r = T.\mathit{sig}(a_1, \ldots, a_n)$ at call site $l$.
The configuration of the analysis is given by four sets.
$\mathit{Src}$ is the set of source methods, and $\mathit{Sink}$ is the set of pairs of a sink method and the position of a sensitive argument of that method.
$\mathit{Trans}$ is the set of transfer rules, and $\mathit{San}$ is the set of pairs of a sanitizer method and an argument position of that method.
$\epsilon$ is the empty context.
\end{sloppypar}

\begin{sloppypar}
The source rule creates a taint object $t_l^{T}$ for each call site $l$ of a source method, where $T$ is the return type of the source method.
A taint object $t_l^{T}$ records both the call site $l$ that created it and the type $T$ of the value.
Once created, a taint object is propagated through local variables, fields, and call boundaries in the same way as ordinary objects, following the rules of Table~\ref{tab:pta-rules}.
However, taint objects are not used to determine the callees of virtual calls.
\end{sloppypar}

\begin{sloppypar}
The transfer rule propagates taint across library methods whose bodies are not analyzed or whose bodies do not move taint objects.
For example, the result \code{s3} of \code{s3 = s1.concat(s2)} must receive the taint of both \code{s1} and \code{s2}, but the body of \code{concat} creates a new string from a new character array, so the taint objects that \code{s1} points to do not reach \code{s3}.
In a transfer rule $(m', u, w)$, $m'$ is the callee of the call statement, and $u$ and $w$ denote the position from which taint comes and the position into which taint goes in the call statement, and each of $u$ and $w$ is an element of the set $\{\mathit{recv}, \mathit{result}\} \cup \{1, \ldots, n\}$.
$\mathit{recv}$ denotes the variable that refers to the receiver object, $j \in \{1, \ldots, n\}$ denotes the $j$-th argument, and $\mathit{result}$ denotes the variable that receives the call result.
We define $\mathit{var}(l, u)$ as the variable at position $u$ of the call statement at call site $l$.
For a call statement $r = x.\mathit{sig}(a_1, \ldots, a_n)$ at call site $l$, $\mathit{var}(l, \mathit{recv}) = x$, $\mathit{var}(l, j) = a_j$, and $\mathit{var}(l, \mathit{result}) = r$, and $\mathit{recv}$ is not used for static calls because they have no receiver variable.
The transfer rule moves the origins of the taint objects that variable $\mathit{var}(l, u)$ points to into variable $\mathit{var}(l, w)$.
The transfer rule creates a taint object that keeps the originating call site $l'$ and changes only the type to the declared type $T_w$ of the receiving variable.
Therefore, even when the taint of a \code{String} moves to a \code{char[]}, the cast rule of Table~\ref{tab:pta-rules} does not filter out the taint object.
\end{sloppypar}

\begin{sloppypar}
The sanitizer rule prevents taint objects from being passed to the designated parameter of a sanitizer method.
The sink rule reports a flow from the source call site $l'$ that created a taint object to the sink call site $l$ when a sensitive argument of a sink method points to that taint object.
\end{sloppypar}

\section{Complete Rules of the Coroutine Runtime Identification}
\label{app:ident}

\begin{sloppypar}
This appendix gives the complete rules that Section~\ref{sec:design:ident} summarizes.
Eq.~(\ref{eq:match}) checks the ratio over methods and the ratio over fields separately, but R8 changes fields more often than methods.
Therefore, for a class with at least $\theta_{\mathit{size}}$ methods, $\mathit{Match}(C, L)$ also holds if the ratio over methods and fields counted together is at least $\theta_{\mathit{cov}}$.
\end{sloppypar}

\begin{sloppypar}
$\mathit{Id}$ and $\mathit{Str}$ find only some classes of the coroutine runtime.
To find the remaining classes, the proposed technique first computes the set $\mathbb{A}$ of app classes as in Eq.~(\ref{eq:app-closure}), using the property that library code does not refer to app code.
\begin{equation}
  \begin{aligned}
  \mathbb{A} = \mathit{lfp}\,\Big( \lambda A.\;
    \mathbb{K}_{\mathit{entry}} \cup
    \{\, C \mid\; & \exists C' \in A.\; C \rightarrow_s C',\;
          \mathit{best}(C) = \bot,\; C\text{ is not a synthetic class}, \\
        & \neg\big(\mathit{Str}(C) \wedge \mathit{Rt}_{\mathit{cls}}(\mathit{parent}(C))\big) \,\} \Big)
  \end{aligned}
  \label{eq:app-closure}
\end{equation}
Eq.~(\ref{eq:app-closure}) means that, starting from the classes that declare entry methods, the classes that refer to app classes are added to the set of app classes repeatedly until the set no longer changes.
$\mathit{lfp}$ is the least fixed point, which denotes the smallest set at which this iteration stops, and $A$ is the set of app classes during the iteration.
$\mathit{best}(C) = \bot$ means that no library class has the same shape as $C$.
In Eq.~(\ref{eq:app-closure}), $\mathbb{K}_{\mathit{entry}}$ is the set of classes that declare entry methods.
An entry method is a method that the Android system calls first when it runs the app, and lifecycle callbacks such as \code{onCreate} of the activities and \code{onStartCommand} of the services declared in the manifest of the app belong to the entry methods.
Therefore, $\mathbb{K}_{\mathit{entry}}$ consists of component classes such as the activities and services written by the app developer, and these classes are always app classes.
$C \rightarrow_s C'$ means that $C$ refers to $C'$ by means other than static method calls and static field accesses.
References include supertypes, the types of fields and methods, object allocations, instance field accesses, and instance method calls.
Static references are excluded because the static class merging of R8 gathers static methods of the app and of libraries into one class, so such a reference does not indicate to which side the referring class belongs.
The expansion of app classes stops at classes with a library shape ($\mathit{best}(C) \neq \bot$) and at synthetic classes in order to prevent the spreading described in C5.
R8 merges app lambdas into library classes of the same shape and gathers code shared by the app and libraries into synthetic classes, so these classes are not regarded as app classes even if they refer to app classes.
$\mathit{parent}(C)$ in the last condition is the superclass of $C$.
This condition excludes from $\mathbb{A}$ a class that has a string constant in $\Sigma_{\mathit{rt}}$ and whose superclass satisfies $\mathit{Rt}_{\mathit{cls}}$.
When R8 merges a coroutine runtime class with a class of another library, the merged class comes to refer to app classes, and without this condition even the coroutine runtime classes that refer to the merged class would enter $\mathbb{A}$.
\end{sloppypar}

\begin{sloppypar}
Because Eq.~(\ref{eq:app-closure}) stops at classes with a library shape, the suspend lambdas of the app, which extend \code{SuspendLambda} and have the same shape as library classes, do not enter $\mathbb{A}$.
To compensate for this, the proposed technique adds to $\mathbb{A}$ the classes that app classes allocate and that only app classes use.
For a class $C$ that a class in $\mathbb{A}$ allocates, such as \code{LoadKt\$load\$a\$1}, which \code{LoadKt} allocates in line~11 of Figure~\ref{fig:load}(b), $\mathit{users}(C)$ is the set of $C$ and the classes outside $\mathbb{A}$ that refer to $C$ directly or through other classes outside $\mathbb{A}$.
If $\mathit{users}(C)$ contains no class that satisfies $\mathit{Rt}_{\mathit{cls}}$, $\mathit{users}(C)$ is added to $\mathbb{A}$, and this process is repeated until $\mathbb{A}$ no longer changes.
Even if $\mathit{users}(C)$ contains such a class, $\mathit{users}(C)$ is added to $\mathbb{A}$ when $C$ is a suspend lambda, $\mathit{users}(C)$ consists only of clone classes split from the same class as $C$, and none of them is an identifying class.
This is because when R8 inlines a function of the coroutine runtime into an app suspend lambda that calls the function, the string constants of the function enter the lambda and the app lambda comes to satisfy $\mathit{Str}$.
\end{sloppypar}

\begin{sloppypar}
Even when R8 renames packages, it keeps the classes that were originally in the same package together in a single renamed package.\footnote{The only exception is when the \code{-repackageclasses} option, which moves all classes into a single package, is specified.}
Therefore, the classes that were in one package of the coroutine runtime are gathered in one package in the APK as well, and the proposed technique decides that a package $P$ is a package of the coroutine runtime by the conditions of Eq.~(\ref{eq:rt-package}).
\begin{equation}
  \begin{aligned}
  \mathit{Rt}_{\mathit{pkg}}(P) \iff\; & \mathit{Rt}_{\mathit{pkg}}^{1}(P) \;\vee\; \mathit{Rt}_{\mathit{pkg}}^{2}(P) \\
  \mathit{Rt}_{\mathit{pkg}}^{1}(P) \iff\; & \big( |P \setminus \mathbb{A}| > \tfrac{1}{2}|P| \big) \\
    & \wedge\; \big( |\{ C \in P \setminus \mathbb{A} \mid \mathit{Sim}(C) \}| \geq \theta_{\mathit{pkg}}\, |P \setminus \mathbb{A}| \big) \\
    & \wedge\; \big( \exists C \in P \setminus \mathbb{A}.\; \mathit{Rt}_{\mathit{cls}}(C) \big) \\
  \mathit{Rt}_{\mathit{pkg}}^{2}(P) \iff\; & \big( |\{ C \in P^{\circ} \mid \mathit{Rt}_{\mathit{cls}}(C) \}| \geq 2 \big) \\
    & \wedge\; \big( |\{ C \in P^{\circ} \mid \mathit{Sim}(C) \vee \mathit{Str}(C) \}| \geq \theta_{\mathit{pkg}}\, |P^{\circ}| \big)
  \end{aligned}
  \label{eq:rt-package}
\end{equation}
Section~\ref{sec:design:ident} describes only $\mathit{Rt}_{\mathit{pkg}}^{1}$.
The first condition of $\mathit{Rt}_{\mathit{pkg}}^{1}$ requires only that the majority of the package are not app classes, because app classes that R8 merged into library classes may remain in a library package.
$\theta_{\mathit{pkg}}$ in the second condition is the minimum ratio of the classes with a coroutine runtime shape in the package.
$\theta_{\mathit{pkg}}$ is set low because R8 also changes the shapes of many coroutine runtime classes, but classes with a coroutine runtime shape are rare in app packages, so app packages do not satisfy this condition even with a low $\theta_{\mathit{pkg}}$.
The third condition is that the package contains at least one class that satisfies $\mathit{Rt}_{\mathit{cls}}$.
$\mathit{Rt}_{\mathit{pkg}}^{2}$ decides on a package by the number of classes that satisfy $\mathit{Rt}_{\mathit{cls}}$ without using $\mathbb{A}$.
$P^{\circ}$ is the set obtained by removing the clone classes of Section~\ref{sec:design:tag} from the classes of $P$.
This is because when a coroutine runtime class refers to a class that R8 merged with app code, $\mathbb{A}$ comes to contain many classes of a coroutine runtime package, and the first condition of $\mathit{Rt}_{\mathit{pkg}}^{1}$ may not hold.
\end{sloppypar}

\begin{sloppypar}
Algorithm~\ref{alg:ident} shows the entire procedure of the coroutine runtime identification.
First, the shapes of all classes are compared with library classes to compute the predicates of Eq.~(\ref{eq:class-preds}) (line~1), and the set $\mathbb{A}$ of app classes is computed with Eq.~(\ref{eq:app-closure}) and the rule that adds the classes used only by app classes (line~2).
Next, the classes that are not app classes and that are in a coroutine runtime package or satisfy $\mathit{Rt}_{\mathit{cls}}$ are taken as the initial set $\mathbb{K}_{\mathit{rt}}$ of coroutine runtime classes (line~3).
A class in a coroutine runtime package is moved to $\mathbb{K}_{\mathit{rt}}$ even if it is in $\mathbb{A}$ (line~4).
The only way in which app code enters a coroutine runtime package is the class merging of R8, so a class of such a package that entered $\mathbb{A}$ is a coroutine runtime class that refers to a class that R8 merged with app code.
However, the classes merged by R8 themselves are excluded from this rule and are decided separately.
A class split by tag splitting is decided per clone class, and a class that has no constructor and only static methods is decided per method with Eq.~(\ref{eq:moved}).
To handle the case in which R8 scatters the classes of the coroutine runtime into packages shared with other code, $\mathbb{K}_{\mathit{rt}}$ is extended with four rules.
The first rule adds the classes all of whose referrers are coroutine runtime classes (lines~5--7).
Such a class is used only inside the coroutine runtime, so it belongs to the coroutine runtime even if R8 changed its shape.
In contrast, an app suspend lambda with a library shape is referred to by app code and is therefore not added.
The second rule adds the classes in coroutine runtime packages that coroutine runtime classes refer to (lines~8--10).
Even if such a class entered $\mathbb{A}$ by referring to a class that R8 merged with app code, it is library code because library code refers to it.
The first and second rules add only classes that coroutine runtime classes refer to, so they do not find classes that only refer to coroutine runtime classes and are not referred to by them.
The package of the Android main-thread dispatcher, provided by the separate library kotlinx-coroutines-android, is such an example.
This package is a small package that works on top of the coroutine runtime, and it does not satisfy Eq.~(\ref{eq:rt-package}) when it has no class that satisfies $\mathit{Rt}_{\mathit{cls}}$.
The third rule finds such packages by references in the opposite direction (lines~11--13).
A package that has no app class, has a class with a coroutine runtime shape, and all of whose classes refer to coroutine runtime classes is library code that is not app code and depends on the coroutine runtime, so it is added to $\mathbb{K}_{\mathit{rt}}$ as a whole.
The fourth rule adds the classes whose superclass is a coroutine runtime class and that coroutine runtime classes refer to (lines~14--16).
This rule finds small coroutine runtime classes that have too few members to be decided either by shape or by string constants.
\end{sloppypar}

\begin{sloppypar}
Next, the set $\mathbb{K}_{\mathit{base}}$ of base classes of state machines is found by structure rather than by names or packages (line~17).
This is because R8 may move all classes into one package.
First, the continuation interface is found as an interface that declares two methods.
One is \code{resumeWith}, which takes an \code{Object} and returns nothing, and the other is a parameterless method that returns the \code{CoroutineContext} interface.
Here, the \code{CoroutineContext} interface must have a method that returns an element interface that extends the \code{CoroutineContext} interface itself.
Then, an abstract class is found that directly implements the continuation interface, whose superclass is \code{Object}, and that has an instance method taking an \code{Object} and returning an \code{Object}.\footnote{R8 may give \code{invokeSuspend} a body that only throws an exception, so the proposed technique does not check whether this method is abstract.}
This class is the topmost base class, which leaves \code{invokeSuspend} to its subclasses, and $\mathbb{K}_{\mathit{base}}$ consists of this class and the abstract classes below it.
\code{ContinuationImpl} and \code{SuspendLambda} in Figure~\ref{fig:load}(c) belong to $\mathbb{K}_{\mathit{base}}$.
\end{sloppypar}

\begin{sloppypar}
The proposed technique does not analyze the bodies of some coroutine support classes either, in addition to those of the coroutine runtime classes, and the set of these classes is denoted by $\mathbb{K}_{\mathit{core}}$ (line~17).
$\mathbb{K}_{\mathit{core}}$ consists of the classes of $\mathbb{K}_{\mathit{base}}$, the classes that directly implement the \code{CoroutineContext} interface, and the classes with $\mathit{best}(C) \in \mathit{Lib}_{\mathit{sup}}$ that do not belong to $\mathbb{A}$ and refer to the types of continuations or of \code{CoroutineContext}.
The operation that combines two \code{CoroutineContext} objects and the operation that looks up an element in a \code{CoroutineContext} are implemented not by the coroutine runtime but by these classes, so the methods of these classes must also be in $\mathbb{M}_{\mathit{op}}$ for the boundary model of Section~\ref{sec:design:boundary} to handle \code{CoroutineContext} objects consistently.
\end{sloppypar}

\begin{sloppypar}
Finally, $\mathbb{M}_{\mathit{op}}$ contains all methods declared by the classes in $\mathbb{K}_{\mathit{rt}}$ and $\mathbb{K}_{\mathit{core}}$, and in addition the static methods of the coroutine runtime that the static class merging of R8 moved into app classes (line~18).
For example, \code{BuildersKt.withContext} in Figure~\ref{fig:load}(b) is in a file facade class that has only static methods, so R8 may merge it with static methods of the app into one class.
Let $\mathbb{M}_{\mathit{mv}}$ be the set of the static methods of the coroutine runtime that were moved into app classes in this way, and membership in $\mathbb{M}_{\mathit{mv}}$ is decided per method as in Eq.~(\ref{eq:moved}).
\begin{equation}
  \begin{aligned}
  m \in \mathbb{M}_{\mathit{mv}} \iff\;
    & \big( m\text{ is a static method} \big) \\
    & \wedge\; \big( \mathit{called}_{\mathit{rt}}(m) \vee \mathit{Rt}_{\mathit{pkg}}(\mathit{pkg}(\mathit{cls}(m))) \vee \mathit{sigMatch}(m) \big) \\
    & \wedge\; \big( \mathit{refs}_s(m) \subseteq \mathbb{K}_{\mathit{rt}} \cup \mathbb{K}_{\mathit{lib}} \big)
    \;\wedge\; \big( \mathit{refs}(m) \cap \mathbb{K}_{\mathit{co}} \neq \emptyset \big)
  \end{aligned}
  \label{eq:moved}
\end{equation}
where $\mathit{called}_{\mathit{rt}}(m)$ means that a method of a class in $\mathbb{K}_{\mathit{rt}}$ or a method in $\mathbb{M}_{\mathit{mv}}$ calls $m$, $\mathit{refs}(m)$ is the set of the APK classes that the parameter types, the return type, and the body of $m$ refer to, and $\mathit{refs}_s(m)$ is the set obtained by removing from $\mathit{refs}(m)$ the classes that are referred to only by static method calls and static field accesses.
Static references are excluded in the third condition for the same reason as in Eq.~(\ref{eq:app-closure}).
Static class merging gathers static methods of the app and of libraries into one class, so the classes that a moved library method calls statically may also be merged with app classes.
In contrast, the fourth condition only checks whether $m$ refers to a class related to coroutines, so it includes static references.
$\mathbb{K}_{\mathit{lib}}$ is the set of the classes with a library shape, the classes of $\mathbb{K}_{\mathit{core}}$, and the interfaces of continuations and of \code{CoroutineContext}, and $\mathbb{K}_{\mathit{co}}$ is the set of the classes of $\mathbb{K}_{\mathit{rt}}$ and $\mathbb{K}_{\mathit{core}}$ and the interfaces of continuations and of \code{CoroutineContext}.
The first and second conditions follow from the property that library code does not call app methods, and the third condition means that the method does not refer to app classes.
The fourth condition excludes shared helper methods such as \code{Intrinsics.\allowbreak areEqual} described in C5.
Such a method is called by the coroutine runtime and does not refer to app classes, but it does not refer to a class related to coroutines and therefore does not satisfy the fourth condition.
\end{sloppypar}

\begin{sloppypar}
$\mathit{sigMatch}(m)$ in the second condition means that the parameter types and the return type of $m$ match those of some static function of the coroutine runtime.
Among the three alternatives of the second condition, Section~\ref{sec:design:ident} describes only $\mathit{sigMatch}(m)$.
Public functions such as \code{withContext} and \code{delay} are not called by the code of the coroutine runtime, so they cannot be found with $\mathit{called}_{\mathit{rt}}$.
However, R8 mostly keeps the parameter types and the return type of a moved function even when it changes the body, so moved functions are found by these types.
As with the method descriptors of Eq.~(\ref{eq:shape}), only the types of framework classes and primitive types are compared by name, and the other types are compared by the name of the library class only when $\mathit{best}$ determines a library class for them.
A method that takes its own enclosing class as a parameter and a method with at most two statements are compiler-generated accessors and are excluded.
A method from which R8 removed unused parameters and whose parameter types R8 narrowed to subtypes is also regarded as matching, but this relaxed comparison is applied only to the methods in a class that already has a method satisfying $\mathit{called}_{\mathit{rt}}$.
This is because other libraries also have similar functions that take the types of the coroutine runtime.
\end{sloppypar}

\section{Details of Per-State Field Splitting and Register Splitting}
\label{app:split}

\begin{sloppypar}
Algorithm~\ref{alg:state-split} shows the procedure of per-state field splitting.
The algorithm takes a state machine method $m$ and the set $\mathbb{K}_{\mathit{base}}$ of base classes of state machines as input.
$\mathbb{K}_{\mathit{base}}$ consists of the base classes found by the coroutine runtime identification of Section~\ref{sec:design:ident}, which are the classes of package \code{kotlin.coroutines.jvm.internal} in builds that keep names.
First, the variable $\kappa$ that holds the continuation in $m$ is found (line~1).
$\kappa$ is a variable that holds an object of a class that extends a class in $\mathbb{K}_{\mathit{base}}$ and has an integer field that is stored, read, and branched on with two or more \code{case}s, and this field is the \code{label} field.
$\kappa$ is \code{this} in a suspend lambda and the local variable \code{c} in a named suspend function such as \code{load} in Figure~\ref{fig:load}(b).
Next, a \code{label} value is determined with Eq.~(\ref{eq:label-write}) for every statement that accesses a reference field of $\kappa$ (lines~4--7).
A field that has even one access whose \code{label} value cannot be determined is put into set $\mathit{Unsplit}$.
Finally, only the fields that are not in $\mathit{Unsplit}$ and that no method other than $m$ accesses are replaced with $f@n$ (lines~8--10).
However, the accesses in a constructor that the class merging of R8 left behind and that no code calls are not counted as accesses outside $m$.
These two conditions ensure that every write and read of a split field is paired by the same \code{label} value, so the transformation does not change the execution semantics.
\end{sloppypar}

\begin{sloppypar}
Register splitting removes the merging that reused registers cause.
An intermediate representation that uses the registers of the bytecode as its local variables, as our intermediate representation does, holds different source variables in one local variable, because the compiler reuses one register for different source variables.
A flow-insensitive pointer analysis therefore merges the objects of these source variables.
This merging also cancels the effect of per-state field splitting, because the object that \code{case 1} reads from a spill field and the object that arrives from \code{case 0} without suspension are held in the same register.
Like static single assignment form, register splitting creates a new variable $v_s$ for each definition $s$ of a variable $v$.
With $\mathit{defs}(s')$ denoting the definitions of $v$ that reach a use $s'$, register splitting replaces $v$ at $s'$ as in Eq.~(\ref{eq:ssa}).
\begin{equation}
  v \text{ at } s' \;\Longrightarrow\;
  \begin{cases}
    v_s & \text{if } \mathit{defs}(s') = \{s\} \\
    v_{s'},\;\; \text{with } \mathit{pt}(c{:}v_s) \subseteq \mathit{pt}(c{:}v_{s'})\;
      \text{for all } s \in \mathit{defs}(s') & \text{if } |\mathit{defs}(s')| \geq 2
  \end{cases}
  \label{eq:ssa}
\end{equation}
A use that only one definition reaches reads the variable of that definition.
A use that several definitions reach reads a join variable $v_{s'}$, and the pointer analysis receives an inclusion constraint from the variable of each reaching definition to $v_{s'}$, which corresponds to a $\phi$ function of static single assignment form.
\end{sloppypar}

\section{Details of the Boundary Model}
\label{app:boundary}

\begin{sloppypar}
This appendix gives the complete determination of roles, which Section~\ref{sec:design:boundary} summarizes.
Even when the receiver object of a virtual call is a placeholder object, the rules of the boundary model are not applied to calls of the methods that \code{Object} declares and of the \code{final} methods of framework classes, because a class of the coroutine runtime cannot override such a \code{final} method.
\end{sloppypar}

\begin{sloppypar}
What each argument means to the coroutine runtime is determined by the parameter types declared by the method signature $\mathit{sig}$ of the call statement.
With $T_j$ denoting the $j$-th parameter type of $\mathit{sig}$, the role $\mathit{role}(\mathit{sig}, j, o)$ of an object $c'{:}o$ that argument $a_j$ points to is determined in the following order.
First, if $T_j$ belongs to the set $\mathbb{T}_{\mathit{loc}}$ of the types of \code{CoroutineContext}, scopes, and continuations, $c'{:}o$ has the $\mathit{loc}$ role.
Objects of these three types all hold or provide a \code{CoroutineContext}, and a \code{CoroutineContext} holds the dispatcher, which determines the thread on which a coroutine runs, and the job of the parent coroutine.
That is, an object with the $\mathit{loc}$ role determines on which thread and under which parent coroutine a coroutine runs.
Otherwise, if $o$ is not an opaque object and $\mathit{type}(o)$ implements a method of a callback type, $c'{:}o$ has the $\mathit{cb}$ role, which denotes a callback that the coroutine runtime calls.
If $T_j$ is \code{Object} or a framework type that declares none of the methods that $\mathit{type}(o)$ implements, the method that the coroutine runtime calls cannot be known from $T_j$ alone.
In this case, an interface that $\mathit{type}(o)$ implements among the interfaces that the methods of the coroutine runtime declare as parameter types is used instead of $T_j$.
This is because R8 widens a parameter type such as \code{Function2} to a supertype such as \code{Serializable} when it merges classes.
In contrast, if $T_j$ is \code{Throwable} or one of its subtypes, $c'{:}o$ is not given the $\mathit{cb}$ role.
The coroutine runtime only keeps an exception and rethrows it, and does not pass an object obtained by calling a method of the exception to another callback.
Otherwise, if $o$ is an opaque object and $T_j$ is not \code{Object}, $c'{:}o$ has the $\mathit{obj}$ role, which denotes an object of the coroutine runtime such as a \code{Flow} or a \code{Deferred}.
The remaining objects have the $\mathit{val}$ role, which denotes a value that the coroutine runtime keeps and returns, such as an element of a channel, and an object that has the $\mathit{cb}$ role when $T_j$ is \code{Object} also has the $\mathit{val}$ role.
For the elements of an array passed to a parameter declared with an array type, the role is determined in the same way with the element type of the parameter as the declared type.
The contents of a container passed to a parameter declared with a container type of the framework and the elements of an \code{Object} array have only the $\mathit{obj}$ role or the $\mathit{val}$ role.
Table~\ref{tab:boundary-rules} shows the rule of each role.
\end{sloppypar}

\section{Details of the Evaluation}
\label{app:eval}

\begin{table}[t]
\centering
\let\origcheckmark\checkmark
\renewcommand{\checkmark}{\textcolor{green!70!black}{\origcheckmark}}
\caption{Analysis variants compared in the evaluation.
  The value in the coroutine-sensitive context column is the length $d$ of the coroutine call string.
  $\ast$ means that the coroutine runtime classes obtained from the mapping file are used instead of the identification results,
  and $\dagger$ means that the coroutine call string is attached only to method contexts and to the heap contexts of state machine objects.
  The heap context length $h$ is 1 in all variants.}
\label{tab:variants}
\footnotesize
\begin{tabular*}{\linewidth}{@{\extracolsep{\fill}}llccccc@{}}
\toprule
Variant & \shortstack{Context\\sensitivity} & $k$ & \shortstack{Tag\\splitting (\textsf{T})}
  & \shortstack{Per-state\\field\\splitting (\textsf{S})}
  & \shortstack{Boundary\\model (\textsf{B})}
  & \shortstack{Coroutine-\\sensitive\\context (\textsf{C})} \\
\midrule
\vB & object & 1 & & & & \\
\vBB & object & 2 & & & & \\
\vBC & call-site & 2 & & & & \\
\vBT & object & 1 & \checkmark & \checkmark & & \\
\vBTT & object & 2 & \checkmark & \checkmark & & \\
\midrule
\vF & object & 1 & \checkmark & \checkmark & \checkmark & 1 \\
\vFt & object & 1 & & \checkmark & \checkmark & 1 \\
\vFs & object & 1 & \checkmark & & \checkmark & 1 \\
\vFc & object & 1 & \checkmark & \checkmark & \checkmark & \\
\vFd & object & 1 & \checkmark & \checkmark & \checkmark & 2 \\
\vFh & object & 1 & \checkmark & \checkmark & \checkmark & 1$^{\dagger}$ \\
\vFm & object & 1 & \checkmark & \checkmark & \checkmark$^{\ast}$ & 1 \\
\bottomrule
\end{tabular*}
\end{table}

\begin{sloppypar}
Four settings unrelated to coroutines are applied identically to all variants.
First, the types of allocation statements that dex2jar replaced with superclasses are restored from the dex code.
Second, cycles of assignments whose points-to sets always become equal are collapsed into a single pointer.
This optimization does not change the analysis results.
Third, calls whose receiver object is a taint object are analyzed in a single context regardless of the origin of the taint object.
This is because, in an object-sensitive analysis, each taint object would create a context and the same method would be re-analyzed as many times as there are sources.
This setting differs from the policy of Tai-e but is applied identically to all variants.
Fourth, the number of targets that a single reflective call can have is not limited, and an \code{Array.newInstance} call whose target class is not a constant is represented by a single array object.
This is because, if the number of targets were limited, the targets that remain at a call exceeding the limit would depend on the processing order, and the analysis results could change from run to run.
\end{sloppypar}

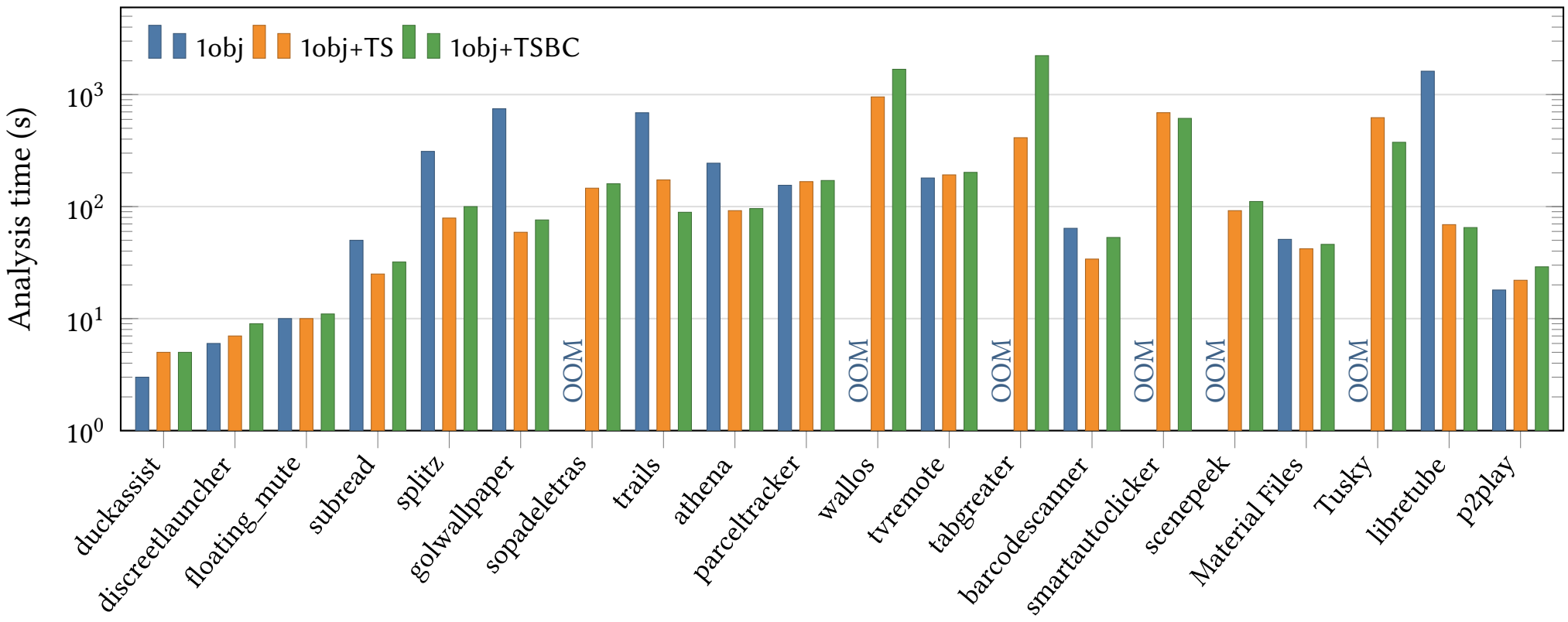
\begin{figure}[t]
\centering
\begin{tikzpicture}
\begin{axis}[
  width=\linewidth, height=5.2cm,
  ybar, bar width=3.2pt,
  ymode=log, log origin=infty, ymin=1, ymax=6000,
  ylabel={Analysis time (s)}, ylabel style={font=\footnotesize},
  xtick={1,...,20}, xmin=0.4, xmax=20.6, xtick pos=bottom,
  xticklabels={duckassist, discreetlauncher, floating\_mute, subread, splitz, golwallpaper, sopadeletras,
    trails, athena, parceltracker, wallos, tvremote, tabgreater, barcodescanner, smartautoclicker,
    scenepeek, Material Files, Tusky, libretube, p2play},
  xticklabel style={rotate=50, anchor=east, font=\scriptsize},
  yticklabel style={font=\scriptsize},
  legend style={font=\scriptsize, at={(0.01,0.98)}, anchor=north west, legend columns=3, draw=none},
  ymajorgrids, grid style={gray!25},
]
\addplot[fill=barA, draw=barA!70!black, line width=0.2pt] coordinates {(1,3) (2,6) (3,10) (4,50) (5,311) (6,747) (8,688) (9,244) (10,155)
  (12,180) (14,64) (17,51) (19,1617) (20,18)};
\addplot[fill=barB, draw=barB!70!black, line width=0.2pt] coordinates {(1,5) (2,7) (3,10) (4,25) (5,79) (6,59) (7,146) (8,173) (9,92) (10,167)
  (11,953) (12,192) (13,412) (14,34) (15,689) (16,92) (17,42) (18,622) (19,69) (20,22)};
\addplot[fill=barC, draw=barC!70!black, line width=0.2pt] coordinates {(1,5) (2,9) (3,11) (4,32) (5,100) (6,76) (7,160) (8,89) (9,96) (10,171)
  (11,1682) (12,202) (13,2225) (14,53) (15,613) (16,111) (17,46) (18,375) (19,65) (20,29)};
\legend{\vB, \vBT, \vF}
\node[font=\scriptsize, rotate=90, anchor=west, text=barA!80!black] at (axis cs:6.73,1.3) {OOM};
\node[font=\scriptsize, rotate=90, anchor=west, text=barA!80!black] at (axis cs:10.73,1.3) {OOM};
\node[font=\scriptsize, rotate=90, anchor=west, text=barA!80!black] at (axis cs:12.73,1.3) {OOM};
\node[font=\scriptsize, rotate=90, anchor=west, text=barA!80!black] at (axis cs:14.73,1.3) {OOM};
\node[font=\scriptsize, rotate=90, anchor=west, text=barA!80!black] at (axis cs:15.73,1.3) {OOM};
\node[font=\scriptsize, rotate=90, anchor=west, text=barA!80!black] at (axis cs:17.73,1.3) {OOM};
\end{axis}
\end{tikzpicture}
\caption{Analysis times of the real-world apps (log scale). The apps are ordered by the size of their dex files, and OOM marks the apps on which \vB{} did not complete because it ran out of memory.}
\label{fig:time}
\end{figure}

\begin{sloppypar}
Table~\ref{tab:bench} shows the composition of CoroBench, Table~\ref{tab:judge} shows the manual verdicts on the flows that only one of \vBT{} and \vF{} reports on the real-world apps, and Table~\ref{tab:ident} shows the accuracy of the coroutine runtime identification, and Figure~\ref{fig:time} plots the analysis times of Table~\ref{tab:apps}.
\end{sloppypar}

\begin{table}[t]
\centering
\caption{Composition of CoroBench. The cases of each app have taint flows that reach a sink through the objects in the second column,
  and the third column lists representative coroutine APIs that the flows pass through. ``--'' means that the flows pass through code generated by the compiler or R8 rather than through a specific API.
  Each app has the same number of positive sinks and negative sinks.}
\label{tab:bench}
\footnotesize
\setlength{\tabcolsep}{4pt}
\begin{tabular*}{\linewidth}{@{\extracolsep{\fill}}l>{\raggedright\arraybackslash}p{5.4cm}>{\raggedright\arraybackslash}p{4.1cm}r@{}}
\toprule
App & Where the tainted object passes & Representative APIs & \shortstack[r]{Positive\\sinks} \\
\midrule
\app{Builders} & Result of a block passed to a coroutine builder & \code{launch}, \code{async}, \code{runBlocking} & 12 \\
\app{ContextSwitch} & Result of a block run on another dispatcher & \code{withContext} & 12 \\
\app{StateMachine} & Local variable stored in a spill field & -- & 20 \\
\app{Bridges} & Result passed from a callback to a coroutine & \code{suspendCancellableCoroutine}, \code{callbackFlow} & 10 \\
\app{Channels} & Element sent and received through a channel & \code{Channel}, \code{produce}, \code{actor} & 12 \\
\app{Flows} & Element propagated along an operator chain & \code{flow}, \code{combine}, \code{zip}, \code{channelFlow} & 19 \\
\app{HotFlows} & State kept and element shared by a flow & \code{StateFlow}, \code{stateIn}, \code{shareIn} & 9 \\
\app{JobsAndContexts} & Exception received by a handler and element of a \code{CoroutineContext} & \code{invokeOnCompletion}, \code{asContextElement} & 10 \\
\app{AndroidScopes} & Result of a block started in a component scope & \code{lifecycleScope}, \code{viewModelScope} & 11 \\
\app{SharedHelpers} & Result of a suspend function shared by coroutines & -- & 11 \\
\app{JavaInterop} & Result returned via Java futures and executors & \code{CompletableFuture}, \code{future} & 7 \\
\app{R8Merging} & Capture field of a lambda class merged by R8 & -- & 12 \\
\app{Cancellation} & Message of an exception or a cancellation cause & \code{cancel}, \code{supervisorScope}, \code{runCatching} & 14 \\
\app{LowLevel} & Result received by a hand-written continuation & \code{startCoroutine}, \code{createCoroutine} & 10 \\
\midrule
Total & & & 169 \\
\bottomrule
\end{tabular*}
\end{table}

\begin{table}[t]
\centering
\caption{Verdicts on the flows that only one of \vBT{} and \vF{} reported on the real-world apps.}
\label{tab:judge}
\footnotesize
\begin{tabular*}{\linewidth}{@{\extracolsep{\fill}}llrrrrr@{}}
\toprule
 & App & Flows & Feasible & Uncertain & FP (confirmed) & FP (presumed) \\
\midrule
Only \vF & subread & 17 & 11 & 6 & 0 & 0 \\
 & libretube & 24 & 0 & 0 & 24 & 0 \\
 & athena & 2 & 0 & 1 & 1 & 0 \\
 & Tusky & 5 & 0 & 0 & 0 & 5 \\
 & tabgreater & 7 & 1 & 2 & 0 & 4 \\
 & Total & 55 & 12 & 9 & 25 & 9 \\
\midrule
Only \vBT & Tusky & 48 & 0 & 0 & 12 & 36 \\
 & libretube & 8 & 0 & 0 & 8 & 0 \\
 & Total & 56 & 0 & 0 & 20 & 36 \\
\bottomrule
\end{tabular*}
\end{table}

\begin{sloppypar}
The real-world apps have no ground truth, so we manually judged the flows that \vBT{} and \vF{} reported differently.
Table~\ref{tab:judge} shows the results.
On 15 of the 20 real-world apps, the source--sink pairs reported by the two variants were exactly the same, and on the remaining 5, we judged the flows reported by only one variant by reading the paths output by the analyzer.
A flow was judged feasible if every step of its path was an assignment, a field access, or a call in app code, and a confirmed false positive if its path contained a step whose types do not match, and we did not run the apps to confirm the verdicts.
None of the 56 flows reported only by \vBT{} was judged feasible.
For 20 of them, the path contains a step whose types do not match.
For example, the 12 flows of Tusky are paths in which a string object passes through a single field of the coroutine runtime and is cast to a job and to an exception in turn, and they arise from analyzing the bodies of the coroutine runtime, which store jobs and exceptions alternately in one field.
The other 36 are reached by exceptions that were created by code unrelated to the sink and merged into the exception object of the same type.
Therefore, within the judged range, there is no evidence that \vF{} missed an actual flow.
Of the 55 flows reported only by \vF{}, 12 are feasible.
Among them, the 11 flows of subread are flows in which a result object passes through a \code{StateFlow} and is delivered to a coroutine body, and \vBT{} loses this object at the atomic reference class described above.
In contrast, 34 are false positives, and the 24 of libretube have a single cause.
R8 made several classes share a single field of type \code{Object} when it merged them, and the analyzer does not filter objects at casts to array types, so objects of other types held in this field enter a \code{char[]} variable.
The 8 flows of libretube reported only by \vBT{} arise at the same cast, so this is a limitation of the underlying pointer analysis rather than of the boundary model.
\end{sloppypar}

\begin{table}[t]
\centering
\caption{Accuracy of the coroutine runtime identification. The ground truth was obtained from the mapping files of R8.}
\label{tab:ident}
\footnotesize
\setlength{\tabcolsep}{4pt}
\begin{tabular*}{\linewidth}{@{\extracolsep{\fill}}lrrrrrrr@{}}
\toprule
 & \multicolumn{5}{c}{Classes} & \multicolumn{2}{c}{Methods} \\
\cmidrule(lr){2-6}\cmidrule(l){7-8}
 & Truth & Identified & Matched & Precision & Recall & Precision & Recall \\
\midrule
discreetlauncher & 49 & 49 & 49 & 1.000 & 1.000 & 0.789 & 0.992 \\
sopadeletras & 190 & 92 & 91 & 0.989 & 0.479 & 0.965 & 0.678 \\
parceltracker & 225 & 219 & 217 & 0.991 & 0.964 & 0.942 & 0.978 \\
Tusky & 251 & 239 & 237 & 0.992 & 0.944 & 0.944 & 0.971 \\
p2play & 364 & 364 & 363 & 0.997 & 0.997 & 0.953 & 0.999 \\
\midrule
Total of 5 real-world apps & 1,079 & 963 & 957 & 0.994 & 0.887 & 0.944 & 0.935 \\
Total of 13 CoroBench apps & 1,419 & 1,409 & 1,375 & 0.976 & 0.969 & 0.898 & 0.980 \\
\bottomrule
\end{tabular*}
\end{table}

\end{document}